\documentclass{aa}
\usepackage{txfonts}
\usepackage{natbib}
\usepackage{color}
\usepackage{graphicx}
\usepackage{hyperref}
\usepackage[separate-uncertainty=true]{siunitx}[=v2]
\usepackage{gensymb}

\bibpunct{(}{)}{;}{a}{}{,}

\newcommand{\Rsun}{\hbox{$\mathcal{R}_\odot$}}
\newcommand{\Msun}{\hbox{$\mathcal{M}_\odot$}}

\DeclareSIUnit\pc{pc}
\DeclareSIUnit\mag{mag}
\DeclareSIUnit\mas{mas}

\begin{document}

\title{HD~152246: A triple system on the brink of instability}

\titlerunning{HD~152246: A triple system on the brink of instability}

\author{
  J.~\v{S}vr\v{c}kov\'a\inst{\ref{prague}}   \and
  D.~Vokrouhlick\'y\inst{\ref{prague}}       \and
  M.~Bro\v{z}\inst{\ref{prague}}             \and
  P.~Harmanec\inst{\ref{prague}}             \and
  B.~Barlow\inst{\ref{UNC}}            \and 
  E.~Budding\inst{\ref{carter}}              \and 
  K.~R.~Pollard\inst{\ref{ucant}}                  
}
\institute{
  Astronomical Institute of Charles University, Faculty of Mathematics and Physics,
  V~Hole\v{s}ovi\v{c}k\'ach~2, CZ-180 00 Praha~8, Czech Republic,~
  \email{svrckovaj@gmail.com}\label{prague}\and
  Department of Physics and Astronomy, University of North Carolina at Chapel Hill, Chapel Hill, NC 27599, USA\label{UNC}\and
  Carter Observatory, 40 Salamanca Road, Kelburn, Wellington 6012, New Zealand\label{carter}\and
  School of Physical and Chemical Sciences - Te Kura Mat\={u}, University of Canterbury, Private Bag 4800, Christchurch 8140, Aotearoa, New Zealand\label{ucant}
}
   \date{Received October 29, 2026, accepted November 17, 2026}

   \abstract 
   {Multiple systems containing massive stars are important engines of galactic evolution and progenitors of neutron stars and black holes, which are some of the most enigmatic stellar-scale objects in the Universe.}  
   {HD~152246 was reported to be a triple system consisting of the inner pair with a period of 6.0049~d, which revolves in a highly eccentric, 470.7~d orbit with a massive tertiary. The inferred eccentricity of the outer orbit, 0.86, is in conflict with the long-term stability of the system. To clarify the situation, we secured a new series of observations and used a more sophisticated model of the system architecture.}   
   {We obtained 376 new spectra of HD~152246 with the CHIRON and HERCULES instruments, extending over two full orbital cycles of the outer star, with particular attention to epochs near pericentre passages of the outer orbit. The currently available interferometric dataset doubles that used in the previous study. We used a numerical model of the system that includes N-body interactions, post-Newtonian relativistic effects, and equilibrium tides.}  
   {HD~152246 is subject to fairly rapid orbital evolution. The observed effects of mutual perturbations of the inner and outer orbits allowed us to obtain a~complete set of elements of the system. The inclination of the inner binary changes by more than $\ang{60}$ over a $85$~yr cycle. In less than five years, the inner binary should become eclipsing. The mean eccentricity of the binary oscillates between $0.04$ and $0.11$ over an $105$~year cycle with an additional smaller-amplitude cycle of $23$~years. The outer orbit eccentricity, $0.748$, places the system on the edge of the instability zone. The inner binary consists of $\SI{15.38\pm 0.21}{\Msun}$ and $\SI{3.309\pm 0.041}{\Msun}$ stars, and the mass of the third component is $\SI{18.05\pm 0.20}{\Msun}$.}  
   {Future photometric observations during the eclipsing binary phase should allow for the determination of the stellar radii and radiative properties of the inner subsystem.}
  
   \keywords{Stars: binaries --
             Stars: early-type --
             Stars: kinematics and dynamics --
             Stars: individual: HD~152246}

   \maketitle

\section{Introduction}
Massive stars ($M\gtrsim\SI{8}{\Msun}$) and their systems are key contributors to galactic evolution. This is because their short lifetimes provide a rapid turnaround of a significant amount of energy and matter enriched by heavy elements into the
interstellar medium. Their huge luminosities allow us to detect them even in the distant early Universe, making them rare probes of that period \citep{Eldridge2022}. Relics of these objects, neutron stars or black holes, became the primary focus of recent astronomical interest with the detection of gravitational waves \citep[see e.g.][]{christensen2022}, and the compact binaries of very massive stars are their immediate precursors \citep{postnov2014,Marchant2021}. Among various types of stars, the most massive show the greatest affinity to aggregate into binary and higher-multiplicity systems \citep[e.g.][]{kob2014,rit2022,off2023,mb2024,nar2025,sana2025}. 
Systems of higher multiplicity are of particular interest because mutual gravitational effects between their components may cause the inner binaries of such systems to become more eccentric, 
resulting in them becoming compact due to stronger tidal forces \citep[e.g.][]{ft2007,naoz2016}.
Additionally, if accurate observations allow us to characterise these interactions, the parameters of the systems, including stellar masses and radii, may be fairly well determined \citep[e.g.][]{Broz2026}.
 
With that background in mind, here we revisit the HD~152246 system, a previously recognised triple that contains at least two massive components \citep{Nasseri2014}. Star A is a massive O-type star that forms a close, $6$~d-period binary with a cooler star B that has not yet been detected in the spectra. This binary orbits around a common centre of gravity with star C, a fast-rotating O-type star, with an orbital period of $470$~d. The observational history, as well as the latest information on the configuration and physical parameters of this system, were presented by \citet{Nasseri2014}.

While already quite complete, one aspect of the HD~152246 system solution catches the reader's eye. In particular, the orbital solution by \citet{Nasseri2014} has a very high value of the eccentricity of the outer orbit. In fact, it is so high that the system does not meet the dynamical stability criteria, such as those in \citet{ek1995}, \citet{Mardling2001}, \citet{Sterzik2002}, \citet{vynatheya2022}, and
Sect.~\ref{s:dyn}. This confusing situation results from a combination of several aspects: (i) the spectroscopic observations available to \citet{Nasseri2014} did not cover epochs near the periastron passage of the outer orbit, making determination of the orbital eccentricity uncertain, (ii) the interferometric data hinting at lower eccentricity were too few, such that their statistical weight in the solution was low, and (iii) their solution assumed fixed Keplerian orbits of the system, while we show below that 
mutual interaction of the two orbits makes them evolve on decadal timescales.

Given the interest in accurately characterising massive multiple systems, our goal here is to understand the HD~152246 puzzle and obtain an improved solution of its orbital configuration and the physical parameters of its components. To do so, we organised an observational spectroscopic campaign, paying close attention to covering epochs of periastron passage of the outer orbit. This is a pre-requisite of the precise orbital solution, including the outer-orbit eccentricity. Our analysis also benefits from additional publicly available interferometric data. Suspecting that the dynamical evolution of the system plays an important role in the analysis of observations extending over little more than two decades, we use a numerical three-body model to fit the available data.

Our paper is organised as follows. In Sect.~\ref{s:obs}, we present new spectroscopic and interferometric data, methods of their reduction, and further analysis. In Sect.~\ref{s:methods}, we present tools that allow us to fit the available data, while in Sect.~\ref{s:models} we are modelling the dynamical evolution of the system. In Sect.~\ref{s:evol} we use the inferred solution of the system to show the evolution of orbital parameters over several decades, and in Sect.~\ref{s:dyn} we explore the orbital evolution over a long timespan (comparable to the estimated age). In particular, we conducted numerical experiments to prove the structural stability of our model for HD~152246. Our conclusions are summarised in Sect.~\ref{s:concl}.

\begin{table}[th]
\caption{\label{tab:interferometry}Interferometric observations of the HD~152246 system.}
\centering
\begin{tabular}{r l c c c c c c c c c c c}
\hline\hline \noalign{\smallskip}
\multicolumn{2}{c}{Date} & RJD & Baselines \\   \hline \noalign{\smallskip} 
2014 & Feb 24 & 56712.3395 & D0-G1-H0-I1 \\
2014 & Apr 4 & 56751.2780 & A1-G1-J3-K0 \\
2014 & May 8 & 56785.4016 & A1-G1-J3-K0 \\
2018 & Apr 23 & 58231.3107 & A0-G1-J2-J3 \\
2022 & Apr 5 & 59674.3179 & A0-G1-J2-J3 \\
2022 & Jul 6 & 59766.1366 & A0-G1-J2-J3 \\
\noalign{\smallskip} \hline
\end{tabular}
\end{table}

\section{Observations}\label{s:obs}

\subsection{Spectroscopy}
During our observational campaign we collected 376 new spectra and managed to cover two periastron passages of the outer orbit: (i) the first in April 2022, and (ii) the second in August 2023. These new data were obtained using two instruments.

The CHIRON echelle spectrograph mounted at the 1.5m SMARTS telescope in the Cerro Tololo Inter-American Observatory was used to acquire 271 spectra during three periods of HD~152246 system visibility: (i) March to October 2021, (ii) March to October 2022, and (iii) March to September 2023. The instrument was set in the fiber mode and the resolution of the spectra was $R \sim \num{25000}$. The spectra were reduced with the standard pipeline of the observatory. The rectification was performed using the method described in the Appendix~A of \citet{Broz2026}.

Another set of 105 spectra was obtained with the HERCULES instrument, a fibre-fed echelle spectrograph at the 1m McLellan Telescope in the University of Canterbury Mount John Observatory. The first batch of these spectra was observed during the March and April 2022 period, while the remaining data were obtained between July and August 2023. 

Apart from the new spectra mentioned above, we also used 26 spectra from the FEROS instrument that were observed over the years 1999 - 2012 and 23 spectra from the BESO spectrograph observed during the years 2009 - 2013. Both of these datasets were already previously described and analysed by \citet{Nasseri2014}.
At this moment, our analysis does not include two spectra obtained by \citet{Hubrig2023} in June 2013 and 2016. These authors used the HARPSpol instrument as part of their search for evidence of a magnetic field in O-type stars.
\citet{Nasseri2014} (Table~2) also summarised all previously reported radial velocity (RV) measurements of HD~152246 between August 1963 and January 1982. Given the orbital evolution of the system, these data would represent a valuable extension of our own observations. However, these RV measurements are sparse in time, and more importantly, we find it difficult to verify their accuracy. Consequently, we did not use them in the present work.

\subsection{Interferometry}

So far eight interferometric observations have been taken by the PIONIER four beam combiner \citep{LeBouqin2011} at the four Auxiliary Telescopes (ATs) of the ESO Very Large Telescope Interferometer (VLTI). The reduced oifits files were downloaded from the Optical interferometry DataBase
\footnote{The Jean-Marie Mariotti Center OiDB service is available at \url{http://oidb.jmmc.fr}.}. Unfortunately, two of the observations are incomplete, so in the end we did not use them in our analysis.
The summary of the observations is provided in Table~\ref{tab:interferometry}. 

The first snapshot was acquired in the 'Intermediate' configuration of the ATs, with the longest baseline $B_\mathrm{max}\sim\SI{82}{m}$ and the corresponding angular resolution $\sim\SI{2}{\mas}$, while the remaining set was acquired in the 'Large' configurations, with the longest baseline $B_\mathrm{max}\sim\SI{140}{m}$ and the angular resolution $\sim\SI{1.2}{\mas}$. PIONIER works in low spectral resolution in the $H$ band ($\SI{1.51}{\um}-\SI{1.76}{\um}$). The first three observations were performed in only three spectral channels, providing spectral resolution $R\sim 18$, while the rest were performed in six spectral channels, resulting in $R\sim 34$.
From all snapshots, we extracted one value of squared visibility per spectral channel and per pair of telescopes and one closure phase per spectral channel and per triangle of telescopes.

\section{Methods}\label{s:methods}

\subsection{Disentangling the spectra and measuring the RVs}

We measured the RVs of the two O-type stars and disentangled their spectra using the KOREL package \citep{Hadrava1995, Hadrava2004}, which is currently available as a Virtual Observatory \citep[VO-KOREL,][]{VOKOREL1, VOKOREL2}. First, we adopted the solution from \citet{Nasseri2014} as an initial estimate of the orbital parameters. We split the CHIRON and HERCULES spectra into two datasets: (i) those before the periastron passage in April 2022; and (ii) the other set obtained at later epochs. Then we disentangled both separately, assuming that the orbital elements did not change much during the time interval covered by the observations (one period of the outer orbit). Similarly, we disentangled the BESO spectra, again assuming no temporal changes of elements, since most of them were observed within one outer orbital period. In the case of the FEROS spectra, which were observed over a longer time interval, we allowed for a linear change in the semi-amplitude of RVs and the argument of periastron.

\begin{figure}
\centering
 \includegraphics[scale=0.6]{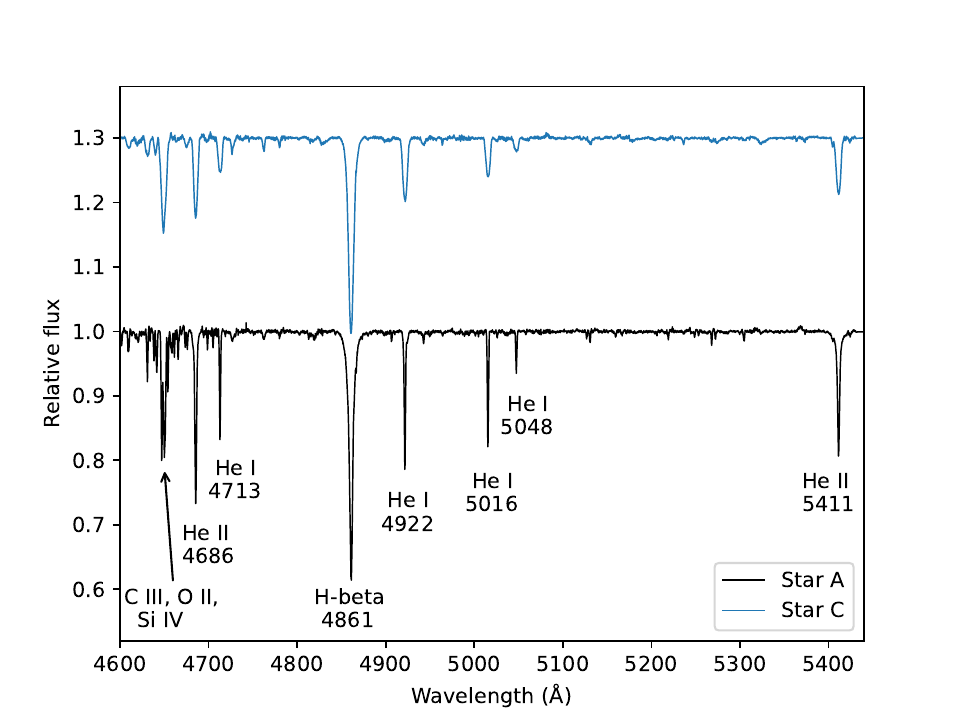}
 \caption{Segment of the disentangled rectified spectra of the HD~152246 system near the Balmer H$\beta$ line, obtained using the CHIRON and HERCULES spectrographs. Due to fast rotation, the lines of component C (blue) are clearly broader than the lines of component A (black). Spectrum of the component C is arbitrarily shifted by 0.3 in relative flux for better visibility.}
\label{fig:spectra}
\end{figure}

We separately disentangled seven shorter segments of spectra around the Balmer H$\beta$ line, helium lines \ion{He}{ii}~4686~\AA, \ion{He}{i}~4713~\AA, \ion{He}{i}~4922~\AA, \ion{He}{i}~5016~\AA, and \ion{He}{i}~6678~\AA, and a slightly longer segment containing blended lines of \ion{C}{iii}~4647.4~\AA, \ion{O}{ii}~4649.1~\AA, \ion{C}{iii}~4650.2~\AA, \ion{O}{ii}~4650.8~\AA, \ion{C}{iii}~4651.0~\AA, \ion{C}{iii}~4651.5~\AA, \ion{C}{iii}~4652.0~\AA, and \ion{Si}{iv}~4654.3~\AA. The disentangled spectra are shifted in wavelength  by a value corresponding to the systemic velocity $v_\gamma$. We measured this velocity separately in each of the four datasets. The composite result is $v_\gamma = \SI{-19.0 \pm 0.6}{\km\per\s}$. We also disentangled a longer segment in the blue part of the spectra containing all the lines mentioned above with the exception of \ion{He}{i}~6678~\AA. This segment is shown in Fig.~\ref{fig:spectra}.

In all analysed spectral segments, the lines of stars A (the heavier component in the inner binary) and C (the outer star) were visible. We also attempted to disentangle all three components at once, but the lines of the least massive component B could not be reliably distinguished from the noise (see Appendix~\ref{appb} for details). 

Note that while disentangling the contribution of individual stars to the composite spectrum, KOREL also adjusts elements of the inner and outer orbits. Therefore, the resulting RVs and spectra assigned to the two O-type components of the system were not confused by possible problems with the orbital solution in \citet{Nasseri2014}.

In our further analyses, we used the RVs obtained from the disentangling procedure. For each observing epoch, we calculated the mean value of RVs from the seven spectral segments and estimated the uncertainties as their root mean square. These RVs are measured with respect to the centre of gravity of the system, so in the further sections we do not need to fit the systemic velocity, as we simply set $v_\gamma = 0$.

\subsection{N-body modelling with PHOEBE}\label{s:phoebe}

To create a more complex model of the HD~152246 system, we used the development version of the PHOEBE software \citep{Prsa2016, Horvat2018, Jones2020, Conroy2020} that includes the possibility of analysing multiple-star systems \citep{Phoebe_multi} and fitting interferometric datasets \citep{Phoebe_int}. To deal with N-body interactions between stars in the system, the code implements a dynamical model based on the REBOUND numerical integrator \citep{Rein2012, Tamayo2020}. The extra features included the first-order post-Newtonian relativistic effects and a simple framework of the tidal interaction between the binary components \citep[restricting here to the equilibrium tide model, see Eq.~(4) in][]{bar2022}.

There were two datasets that the model aimed to fit: (i) interferometry, in particular the squared visibilities and closure phases, and (ii) spectroscopy, namely all available RVs with the exception of the few old RVs. We used estimated uncertainties of the observations to construct the non-dimensional target function $\chi^2$ defined in the usual way as
\begin{equation}
    \chi^2 = \sum\frac{(O-C)^2}{\sigma^2}\, ,
\end{equation}
where $O$ are the measured data points, $\sigma$ are their respective standard deviations, and $C$ are the corresponding data points calculated from the model \citep[the summation goes over available data;
e.g.][Chap.~15]{nr2007}. As usual, minimisation of $\chi^2$ over a certain parameter space provides the best model of the HD~152246 system. We did not use any particular weighting in favour of either of the two observational datasets, implying $\chi^2=\chi_{\rm rv}^2+\chi_{\rm if}^2$, with the two parts corresponding to RVs and interferometry. We proceeded in three steps, going from simple to more complicated models of the system.

\section{Modelling the system}\label{s:models}

\subsection{Fixed-orbit model with partial datasets}

First, we fitted the available RV data piecewise in time using the simplest-possible model with constant orbital elements of the inner and outer orbits. To that goal, we split the observations into three sets:
(i)~collected CHIRON and HERCULES data from 2021 and 2022 seasons, with the latter restricted only to the outer orbit pericenter passage in April 2022, (ii) collected CHIRON and HERCULES data from April 2022 till 2023, and (iii) collected all RVs from spectra obtained by FEROS and BESO instruments, therefore extending over more than a decade-long period of time from 1999 to 2013 seasons.
The interferometric observations were not included at this stage. The orbital parameters of the first two models using datasets (i) and (ii) were very similar, while those from the dataset (iii) were
different. The most striking difference consisted of the semi-amplitude $K_{\rm in}$ of the RV curve of star A at the 6~day signal (the inner orbit). Although the first two models had $K_{\rm in}\simeq \SI{51}{\km\per\s}$ (2021-2023 seasons), the last model had $K_{\rm in}\simeq \SI{32}{\km\per\s}$ (1999-2013 seasons). Since $K_{\rm in}\propto \sin i_{\rm in}$, this test demonstrates that the inner binary-orbit inclination must have changed significantly over only a decade-long period.

\subsection{Point-mass N-body model for all data}\label{nbody}

Having verified that a successful model requires time-dependent orbital elements, we replaced the fixed-orbit assumption with N-body dynamics provided by the REBOUND integrator. At this stage, we included only mutual gravitational effects of the three stars idealised as point-masses. The simulation included Newtonian and post-Newtonian dynamics. As for the data, we now used all RVs together and also included all available interferometric observations.

We chose RJD 59600 (i.e. Jan~20, 2022) as a reference epoch at which the osculating (instantaneous Keplerian) orbital elements and other model parameters were adjusted by the Nelder-Mead minimisation algorithm (simplex). This selected reference epoch was chosen to be about three months before the periastron passage in 2022. The RV values from the disentangling procedure may have a larger realistic uncertainty during the rapid pericentre passage of the outer star and choosing the reference epoch too close could affect the accuracy of the solution.

The minimisation algorithm included the following set of 16 parameters: 
\begin{itemize}
\item {\it Eight parameters characterising the inner orbit}: sidereal orbital period
 $P_\mathrm{in}$, epoch of the superior conjunction $T_{\rm s,in}$, eccentricity
 $e_\mathrm{in}$, mass ratio $q_\mathrm{in}$, orbital inclination $i_\mathrm{in}$,
 argument of periastron $\omega_\mathrm{in}$, longitude of the ascending node
 $\Omega_\mathrm{in}$, projection of the semi-major axis of star A $a_\mathrm{A} 
 \sin i_\mathrm{in}$;
\item {\it Seven parameters characterising the outer orbit}: orbital period $P_\mathrm{out}$,
 epoch of the superior conjunction $T_{\rm s,out}$, eccentricity $e_\mathrm{out}$,
 mass ratio $q_\mathrm{out}$, orbital inclination $i_\mathrm{out}$, argument of
 periastron $\omega_\mathrm{out}$, longitude of the ascending node $\Omega_\mathrm{out}$;
\item and distance of the system $d$.
\end{itemize} 
For most of them, we already had an initial estimate based on the fixed-orbit solution that facilitates convergence. However, in some cases, the initial guess was less certain, yet some limits may be inferred from general arguments.
For example, since the inner binary is only an SB1-class, and was not resolved in interferometry, in usual binary practice it would not be possible to determine $i_\mathrm{in}$, $q_\mathrm{in}$ or $\Omega_\mathrm{in}$ individually. However, an upper limit on $q_\mathrm{in}$ can be estimated using the lack of spectral lines of star B in the spectra. A constraint on $i_\mathrm{in}$ and $\Omega_\mathrm{in}$ may be set due to an upper limit on the mutual angle $J$ of the inner and outer orbital planes.
In particular, stability requires $J\leq 40^\circ$; otherwise the Lidov-Kozai mechanism due to quadrupole interaction would push the maximum value of $e_{\rm in}$ too high in the present model 
\citep[e.g.][]{har1968,sod1982,sod1984,ft2007}. This condition translates into a restriction on the admissible values of $i_\mathrm{in}$ and $\Omega_\mathrm{in}$. Further correlations follow from $a_\mathrm{A} \sin i_\mathrm{in}$ and $a_\mathrm{out}$, given
by the RV semi-amplitudes, the angular size of the outer orbit, and the distance, linked through $i_\mathrm{in}$, $q_\mathrm{in}$, and $q_\mathrm{out}$. This sets yet another constraint on the possible values of the inner inclination $i_\mathrm{in}$ (not all values of $i_\mathrm{in}$ can be combined with an allowed value of $q_\mathrm{in}$ in such a way that they would yield the correct value of $a_\mathrm{out}$).

Defining thus an interval in the parameter space where the solution should exist, we let the optimisation algorithm converge towards a parameter set that provides the minimum of the target function $\chi^2$.
At convergence, the best-fit model reaches an excellent agreement with the RVs from the CHIRON and HERCULES instruments. The RVs from the FEROS and BESO instruments and the  interferometric observables are also justifiably close to the model predictions, although their fit is admittedly worse than that of CHIRON and HERCULES data. The corresponding contributions to the total $\chi^2 = 1386$ are: 
(i) $\chi_{\rm rv}^2=698$ fitting 838 RVs (in particular $\chi_{\rm rv, F}^2=126$ fitting 52 FEROS data points and $\chi_{\rm rv, B}^2=136$ fitting 44 BESO data points); and (ii) $\chi_{\rm if}^2=688$ fitting 317 interferometric observables in total. 
The model seemingly captures the main trends of the data. However, the model still fails to match some of the accurate interferometric observations and the residuals reached $2\sigma$ to occasionally a $4\sigma$ level of the reported uncertainties. Clearly, the model misses some important physical phenomenon.

\subsection{Model with tidal interaction}\label{nbodytide}

Intrigued by the mismatch of the point-mass triple-star model, we now test the possible role of the mutual tidal interaction between the inner binary components. In particular, our objective was to analyse whether the misfit of the BESO and FEROS RVs and some of the interferometry measurements may be removed by including these tidal effects. We use a model that assigns each of the two stars in the inner binary two empirical parameters, namely (i) the Love number $k_2$ as an expression of the equilibrium response to an external gravitational field of the other star in the binary, and (ii) the time lag $\tau$, expressing the non-conservative component of the tide (potentially leading to a secular change in $a_{\rm in}$ and $e_{\rm in}$). Since the point-mass model of HD~152246 is already close to reality, we do not want to overparameterise the model here. We thus neglect the tide on the unseen star B in the binary and adopt a conservative tide model for star A (thus using $\tau=0$). This leaves us with a single additional parameter $k_2$ of star A.

The principal effect of the implemented tide model consists of an additional contribution to the inner orbit pericenter precession. We note that $k_2$ is close but not equal to the standard apsidal motion constant traditionally used in studies of binary systems \citep[e.g. Eqs.~(1) and (2) in][]{sod1984}. In fact, the Love number $k_2$ here is effectively twice the value of the apsidal motion constant. 

Here we thus extended the parameter set of the model presented in Sect.~\ref{nbody} by $k_2$ of star A. In order to have an a priori idea of its expected value, we turned to the stellar model prediction in \citet{cg1995,claret2019,claret2024}.
Given the estimated stellar mass of $M_A \simeq 15$~$\Msun$, the reasonable $k_2$ should be in the range $0.01-0.04$ (we allow a slightly larger range to effectively account for the tide on star B). We therefore set $k_2=0.02$ to be a starting guess of this parameter; otherwise, all other parameters are the best-fit values from the N-body model above. We chose the same reference epoch, RJD 59600, and let PHOEBE optimise the 17 parameters of this new model.

\begin{figure*}
\centering
 \includegraphics[scale=0.60]{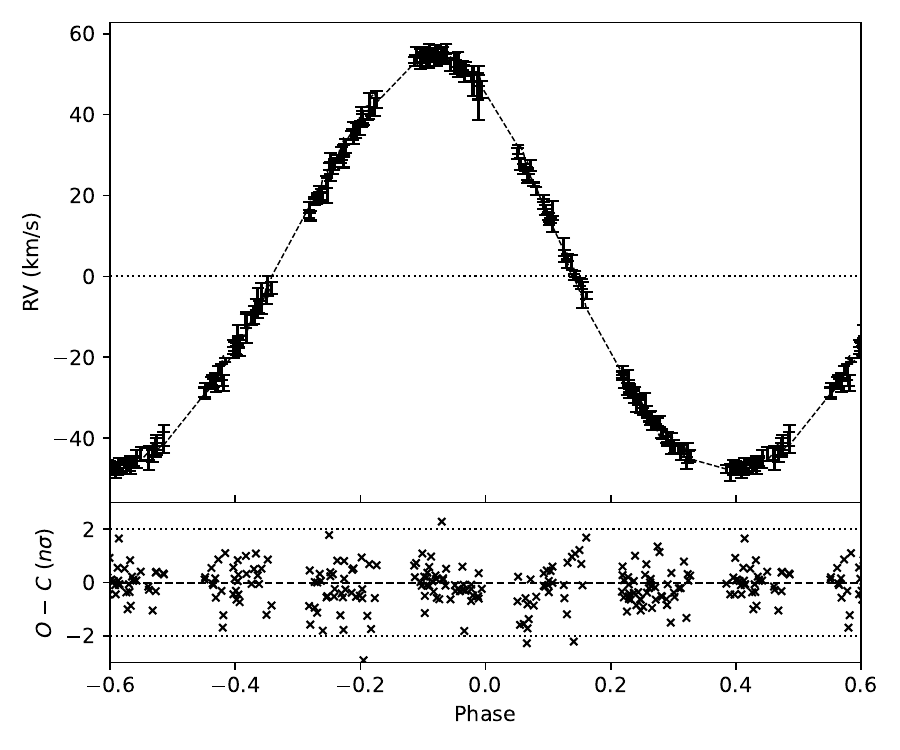}
 \includegraphics[scale=0.60]{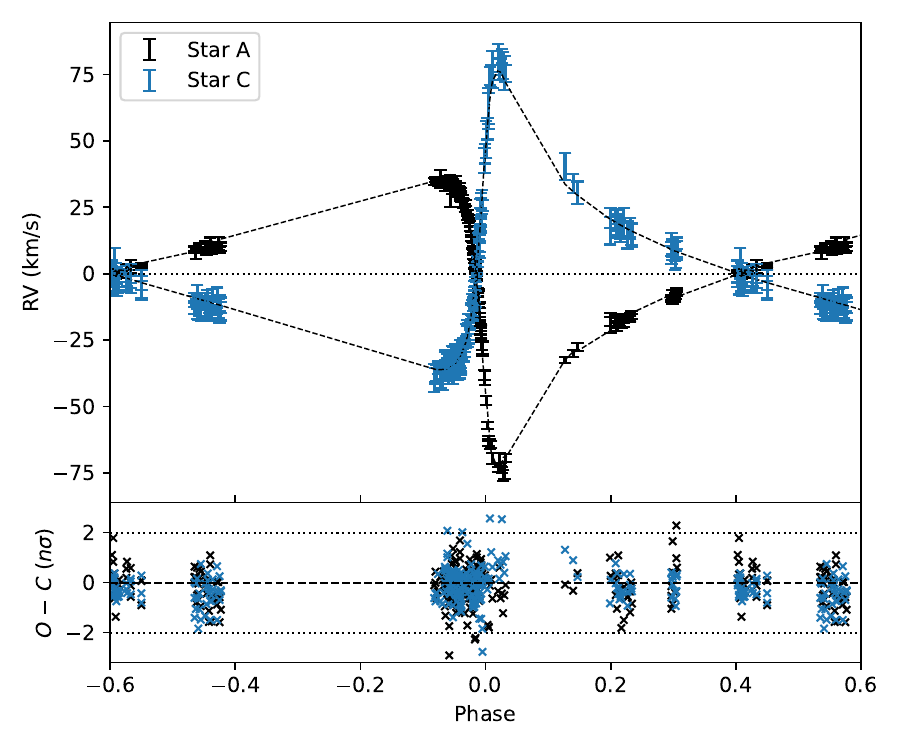}
  \caption{Example of the RV fit for the converged HD~152246 model  with N-body dynamics extended by the equilibrium tide interaction of the stars in the inner binary. Subsets of data from the CHIRON and HERCULES instruments obtained during one cycle of the outer orbit in between March 2021 and May 2022 are shown together with their estimated uncertainty. The RVs of the star A, corrected for the motion on the outer orbit and folded onto the corresponding phases in the inner 6-d period, are shown in the left panel. The right panel shows the same RVs of the star A, but corrected for the motion on the inner orbit (black points) and the RVs of star C (blue points). Residuals of the model in units of standard deviation of each data point individually are shown at the bottom. The systemic RV of the whole system $v_\gamma$ has been subtracted from all data points. The dashed line in the upper panels is the model prediction with constant orbital elements of RJD 59600 epoch (Table~\ref{tab:Phoebe-sol}). Even though the numerical solution obviously assumes time-dependent orbital elements, the assumption of their constant values is used only for the purpose of the figure (which then requires one to use only RVs sufficiently close to the reference epoch).}
\label{fig:RVs}
\end{figure*}

As expected, the best-fit model reaches a better agreement with the RVs from the CHIRON and HERCULES instruments, surpassing that of the point-mass model. The fit of the RVs of the FEROS and BESO instruments and especially the interferometric observables improve significantly compared to the model in Sect.~\ref{nbody}. The corresponding contributions to $\chi^2$ are: 
(i) $\chi_{\rm rv}^2=632$ fitting the RVs (vs. 698 in the point-mass model) and (ii) $\chi_{\rm if}^2=555$ fitting the interferometry (vs. 688 in the point-mass model). 
Figure~\ref{fig:RVs} illustrates the quality of the RV fit for the CHIRON and HERCULES data between March 2021 and May 2022. The RVs corresponding to the inner and outer orbits are shown separately on the two panels, each referring to the phase of the respective period. The residuals in units of the measurement standard deviation are shown in the bottom of each panel. 
The standard deviation of their distribution about zero mean is only $0.74$, in units of measurement $\sigma$, pointing to an excellent model performance. The standard deviation of the residuals of BESO and FEROS is approximately twice as large, in particular $1.51$ in units
of measurement $\sigma$.
Figures~\ref{fig:visibilitiest} and \ref{fig:closure-phases} show two examples of interferometric observables. The model now does not exhibit spurious offsets or drifts in any of the respective variables. Although the parameter $k_2$ has been added to the model, the improvement is not only quantitative but also qualitative. The best-fit value of the star~A Love parameter $k_2=0.015$ is within the expected range \citep{claret2024}. Therefore, we sampled the parameter space via the MCMC algorithm to obtain the final solution, including information about the uncertainty of the solved-for parameters. Their values and other derived quantities are given in Tables \ref{tab:Phoebe-sol} and \ref{tab:Phoebe-sol2}, and the usual corner plot showing their weak correlations is shown in Appendix~\ref{appa}.

At first glance, the error of the outer orbit eccentricity may seem to be too small to be realistic. We performed a simple test, when we shifted the value of $e_{\rm in}$ by $1\sigma$, fixed it, and let all other parameters converge. The total non-reduced $\chi^2$ increased by 1, as we would expect from a realistically estimated error.

\paragraph{Stability.}
In comparison with the results of \citet{Nasseri2014}, there are two major improvements: (i) thanks to a richer observational dataset and additional parameter constraints provided by dynamical effects, we can now derive complete information about the orbital configuration and physical parameters of the system (including all three stellar masses), and (ii) the outer-orbit eccentricity $e_{\rm out}$ is now significantly lower \citep[0.748 vs 0.86 in][]{Nasseri2014}.

Still, according to our solution, HD~152246 is on the brink of dynamical instability. Its borderline position is expressed by the fact that the nominal criteria obtained for coplanar systems by \citet{ek1995} or \citet{Mardling2001} would classify it as unstable. If a correction for the mutual inclination of the inner and outer orbits is taken into account, for instance, as suggested by
\citet{ma1999,Mardling2001}, \citet{Sterzik2002}, or \citet{vynatheya2022}, HD~152246 becomes barely stable. Given the uncertainty of the simple analytic formulations, we explore the long-term stability of the HD~152246 system using the numerical simulations in Sect.~\ref{s:dyn}.

\begin{table}
 \begin{center}
 \caption{Primary parameters of the PHOEBE orbital solution of the HD~152246 system based on all RVs and available interferometric observations.} 
  \label{tab:Phoebe-sol}			
    \begin{tabular}{ll}
      \hline \hline \noalign{\smallskip}
\multicolumn{2}{c}{Inner orbit (A + B)} \\ \hline \noalign{\smallskip}
$P_\mathrm{in}$ (d) &  $ 6.003441 \pm 0.000038 $\\
$T_{\rm s,in}$ (RJD) & $ 59672.0747 \pm 0.0032 $ \\ 
$e_\mathrm{in}$ & $ 0.0774 \pm 0.0019 $ \\
$q_\mathrm{in}$ & $ 0.2162 \pm 0.0022 $ \\
$i_\mathrm{in}$ $(^\circ)$ & $ 112.75 \pm 1.0 $ \\
$\omega_\mathrm{in}$ $(^\circ)$ & $ 34.5 \pm 1.3 $ \\
$\Omega_\mathrm{in}$ $(^\circ)$ & $ 169.2 \pm 0.8 $ \\
$a_\mathrm{A} \sin i_\mathrm{in}$ (\Rsun) & $ 6.029 \pm 0.009 $ \\
\noalign{\smallskip}
\hline \noalign{\smallskip}
\multicolumn{2}{c}{Outer orbit (A + B) + C} \\ \hline \noalign{\smallskip}
$P_\mathrm{out}$ (d) & $ 470.552 \pm 0.023 $ \\
$T_{\rm s,out}$ (RJD) & $ 59687.781 \pm 0.033 $ \\ 
$e_\mathrm{out}$ & $ 0.7484 \pm 0.0008 $ \\
$q_\mathrm{out}$ & $ 0.9666 \pm 0.0065 $ \\
$i_\mathrm{out}$ $(^\circ)$ & $ 125.91 \pm 0.12 $ \\
$\omega_\mathrm{out}$ $(^\circ)$ & $ 119.56 \pm 0.12 $ \\
$\Omega_\mathrm{out}$ $(^\circ)$ & $ 199.49 \pm 0.11 $ \\
 \noalign{\smallskip}
      \hline \noalign{\smallskip}
$d$ (pc) & $ 1524 \pm 8 $ \\
$k_2$ & $ 0.015 \pm 0.009 $ \\
 \noalign{\smallskip}
      \hline
    \end{tabular}
  \end{center}
\tablefoot{The 8 parameters characterising the inner orbit are: sidereal orbital period $P_\mathrm{in}$, epoch of the superior conjunction $T_{\rm s,in}$, eccentricity $e_\mathrm{in}$, mass ratio $q_\mathrm{in}$, orbital inclination $i_\mathrm{in}$, argument of periastron $\omega_\mathrm{in}$, longitude of the ascending node $\Omega_\mathrm{in}$, and projection of the semi-major axis of star A $a_\mathrm{A} \sin i_\mathrm{in}$. The outer orbit is characterised by 7 parameters: orbital period $P_\mathrm{out}$, epoch of the superior conjunction $T_{\rm s,out}$, eccentricity $e_\mathrm{out}$, mass ratio $q_\mathrm{out}$, orbital inclination $i_\mathrm{out}$, argument of periastron $\omega_\mathrm{out}$, and longitude of the ascending node $\Omega_\mathrm{out}$. The additional two parameters are the distance of the system $d$ and the Love number of star A $k_2$.  The osculating elements are defined for the epoch RJD 59600.}  
\end{table}

\begin{table}
 \begin{center}
 \caption{Dependent parameters of the HD~152246 system derived from the PHOEBE solution in Table~\ref{tab:Phoebe-sol}.} 
  \label{tab:Phoebe-sol2}			
    \begin{tabular}{ll}
      \hline \hline \noalign{\smallskip}
$T_{\rm p, in}$ (RJD) & $ 59671.267 \pm 0.021 $ \\ 
$T_{\rm p, out}$ (RJD) & $ 59691.611 \pm 0.052 $ \\ 
$M_\mathrm{A}$ ($\Msun$) & $ 15.38 \pm 0.21 $ \\
$M_\mathrm{B}$ ($\Msun$) & $ 3.309 \pm 0.041 $ \\
$M_\mathrm{C}$ ($\Msun$) & $ 18.05 \pm 0.20 $ \\
$M_\mathrm{tot}$ ($\Msun$) & $ 36.74 \pm 0.33 $ \\
$a_\mathrm{in}$ ($\Rsun$) & $ 36.88 \pm 0.17 $ \\
$a_\mathrm{out}$ ($\Rsun$) & $ 846.2 \pm 3.4 $ \\
$M_\mathrm{anom, in}$ ($^\circ$) & $ 358.0 \pm 0.2 $ \\
$M_\mathrm{anom, out}$ ($^\circ$) & $ 292.84 \pm 0.03 $ \\ 
 \noalign{\smallskip}
      \hline
    \end{tabular}
  \end{center}
\tablefoot{$T_{\rm p}$ are epochs of pericentre passage of the respective orbit, $(M_\mathrm{A},M_\mathrm{B},M_\mathrm{C})$ are masses of the respective component, $M_{\rm tot}$ is the total mass, $a$ are semimajor axes of the respective orbit, and $M_{\rm anom}$ provide the value of the mean anomaly at the reference epoch.}
\end{table}

\begin{figure}
\centering
	\includegraphics[scale=0.6]{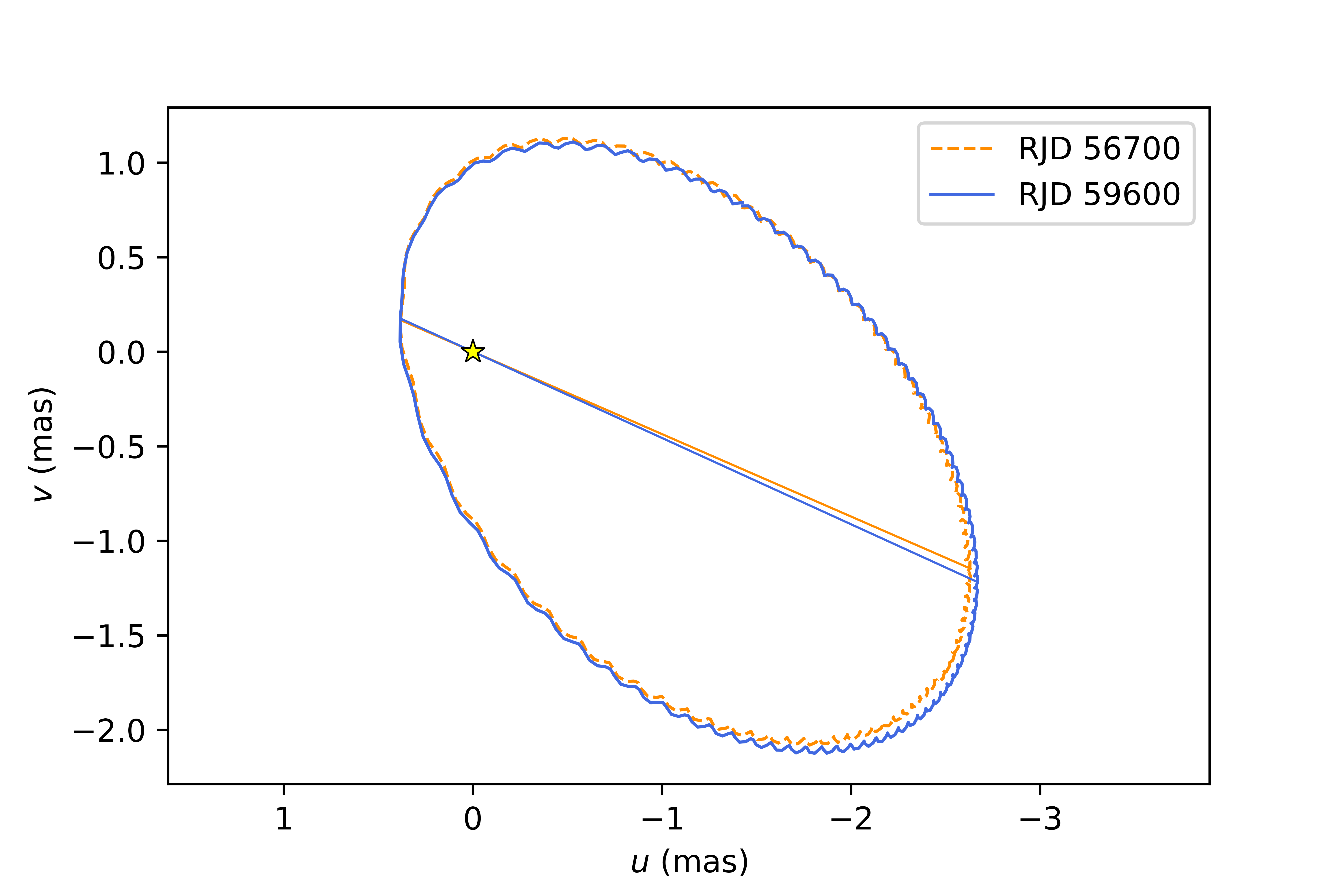}
    \caption{Astrometric orbit of HD~152246. Blue and orange ellipses show the time evolution of the orbit between the epoch of the first interferometric observation in Table \ref{tab:interferometry} and the reference epoch of the solution in Table \ref{tab:Phoebe-sol}. The small tilt of the long axis and a larger projected long axis at the later epoch is an expression of the outer-orbit pericenter precession and inclination change (Figs.~\ref{fig:inclination2} and \ref{fig:argperi}). Star C is located at the origin of the plot, while star A moves along the shown trajectory. The small wiggles reflect the inner-orbit barycentric motion of star A.}
\label{fig:astrometric-orbit}
\end{figure}
\begin{figure}
\centering
	\includegraphics[scale=0.5]{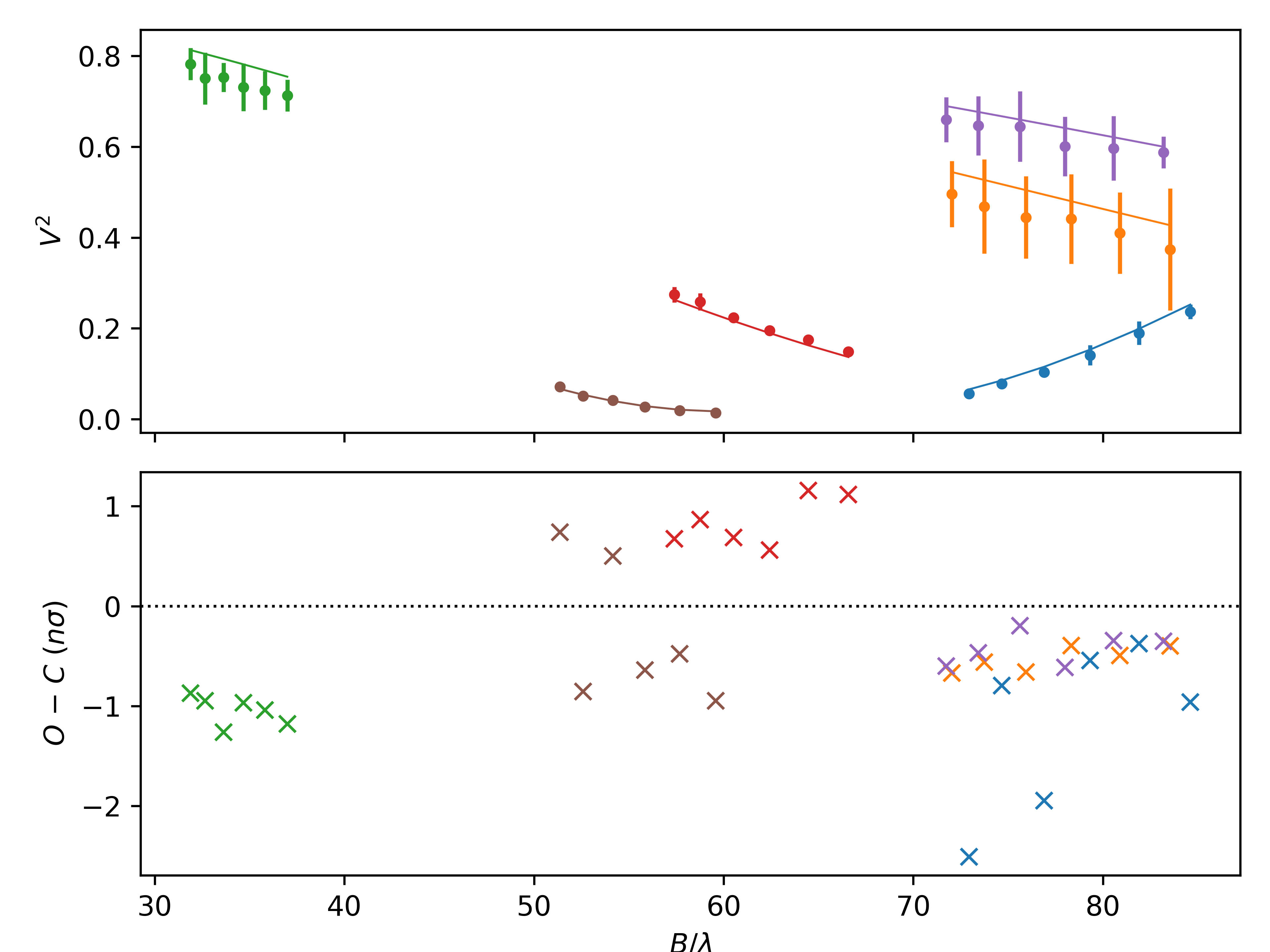}
    \caption{Fit of the squared visibilities from the observation on July~6, 2022 (RJD 59766). Each colour represents a different baseline. Observations with their uncertainty (symbols) compared with the model (lines) are in the top panel. Residuals expressed in units of standard deviation of each data point are shown in the bottom panel.}
\label{fig:visibilitiest}
\end{figure}

\begin{figure}
\centering
	\includegraphics[scale=0.55]{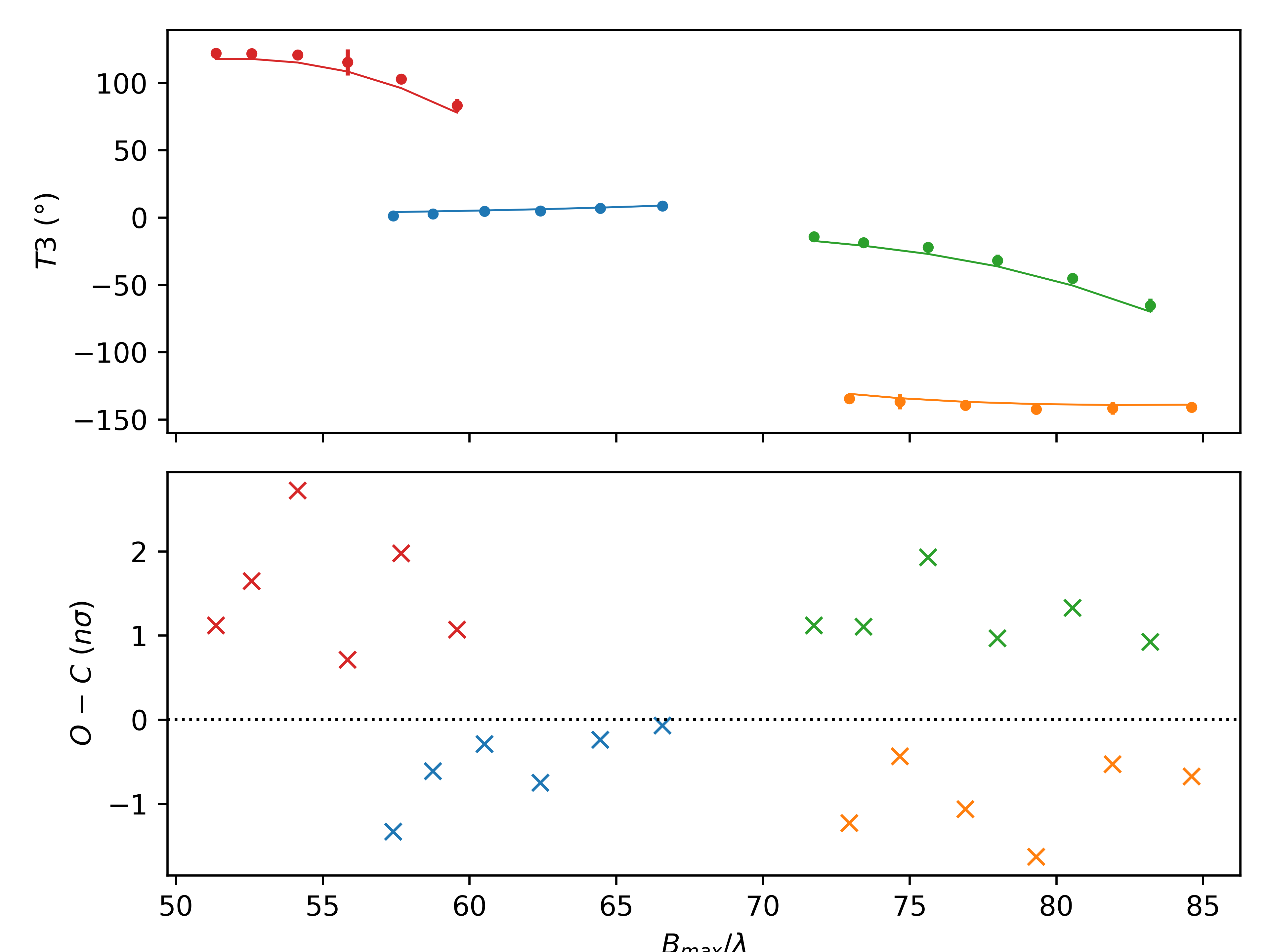}
    \caption{Fit of the closure phases from the observation on July~6, 2022 (RJD 59766). Each colour represents a different baseline triangle. Observations with their uncertainty (symbols) compared with the
    model (lines) are in the top panel. Residuals expressed in units of standard deviation of each data point individually are shown in the bottom panel.}
\label{fig:closure-phases}
\end{figure}

\paragraph{Distance.}
Our solution provides a HD~152246 distance of $1524\pm 8$~pc (albeit a formal uncertainty). This is less than $d_\mathrm{Gaia}=1890 \pm 120$~pc derived from the Gaia DR3 parallax
$\SI{0.530 \pm 0.033}{\mas}$ \citep[e.g.][]{Bailer-Jones2021}. This discrepancy is not that surprising, since the quoted Gaia solution did not account for the structure of the system, in particular, the motion of its photocentre \citep[compare with Sect.~5.1. in][where the same problem has been discussed for the $\xi$~Tauri system]{Broz2026}. Presumably, the hierarchical models in the forthcoming Gaia DR4 catalogue will help to resolve the issue.

\citet{Nasseri2014} discussed the relation of HD~152246 to a well-studied young open cluster NGC 6231, which resides in the Sco OB1 association \citep[][]{sung2013,sana2008,kuhn2017a,kuhn2017b,banyard2022}. The distance of the cluster is $d=\SI{1630 \pm 150}{\pc}$ \citep{Meij2021}. The angular distance between the centre of the cluster and HD~152246 is about \ang{;45;}, so the distance of HD~152246 from our solution places it in the immediate vicinity of the cluster (roughly within \SI{25}{\pc}). In this view, it is among many other past members of NGC 6231 that are on their way to escape into the Galactic field.

\begin{table}
\centering  
\caption{Physical parameters obtained from fitting the disentangled spectra in PYTERPOL.} 
\label{tab:pyterpol}              
\begin{tabular}{l l l}    
\hline\hline \noalign{\smallskip}           
Parameter & Star A & Star C\\   
\hline \noalign{\smallskip}
$T_\mathrm{eff}$ (K) & $32800 \pm 1000 $ & $33500 \pm 1000$ \\
$\log g$ & $3.8 \pm 0.2$ & $4.0 \pm 0.1$ \\
$v_\mathrm{r} \sin i$ (\SI{}{\km\per\s}) & $64 \pm 5 $ & $200 \pm 20$ \\
$L_\mathrm{R}$ & $0.425 \pm 0.01$ & $0.57 \pm 0.05$ \\
\hline                    
\end{tabular}
\end{table}

\subsection{Physical parameters of the components}
We used the Python code PYTERPOL \citep{Nemravova2016} to fit the disentangled spectra of components A and C with synthetic spectra from the OSTAR database \citep{Lanz2003}. As a result, we obtained the effective temperature $T_{\rm eff}$, surface gravity $\log g$, projection of rotational velocity $v_{\rm r}\sin i$, and normalised relative luminosity $L_{\rm R}$ of the two luminous stars (see the Table \ref{tab:pyterpol}). The temperatures and $\log g$ of both components agree with the expected values for O-type stars \citep{Martins2005}.

Since the inclination of the inner orbit has changed significantly over the years, there is a possibility that the inner binary could become eclipsing in the future. In order to estimate when the eclipsing phase can begin, we need to know the stellar radii of components A and B. Therefore we used the stellar evolution tool BONNSAI \citep{Schneider2014} to estimate the radius of star A and the age of both stars A and C. Assuming that the age of star B is the same and knowing its mass, we can also estimate the radius of star B from the stellar evolution models.  

As an input for BONNSAI, we used the masses from Table~\ref{tab:Phoebe-sol2} and effective temperatures and $\log g$ from Table~\ref{tab:pyterpol}. 
In case of star C, we found single star evolution models with ages $3.7^{+1.2}_{-1.7}$~Myr and radius $\SI{6.5 \pm 0.6}{\Rsun}$ that are in agreement within uncertainties with all the input parameters. 
We were unable to find evolution models that would fully reproduce the input parameters of star A. The closest models had a slightly lower effective temperature, $30300^{+800}_{-1100}$~K, and a higher value of $\log g = 4.05 \pm 0.13$. The age range of these models is $5.8^{+1.7}_{-2.8}$~Myr and the radii are $6.5^{+1.1}_{-0.5}~\Rsun$.
The age of the system is quite uncertain, but it is young enough that star B has not evolved away from the main sequence. The uncertainty of $\pm 2$~Myr should not make a huge difference, as the lower-mass star B evolves on a much longer timescale than the other two massive components. We continued, assuming the age of the system (and thus also star B) to be roughly $5$~Myr, and used it as an input for BONNSAI together with its mass $M_B$ from Table \ref{tab:Phoebe-sol}. We obtained a possible range of the star B radius $R_B = 2.00^{+0.21}_{-0.13}$. These parameters are only used to predict if and when the inner binary becomes eclipsing. Photometric observation of the possible future eclipses can then be used to properly determine the parameters of the individual stars.

\section{Short-term evolution of the HD~152246 triple}\label{s:evol}
In order to understand the main features of temporal evolution of inner and outer orbits of the HD~152246 triple, we used the REBOUNDx software to fit the available observations. The orbital elements presented are given in the usual observer reference frame. 

\begin{figure}
\centering
\includegraphics[scale=0.6]{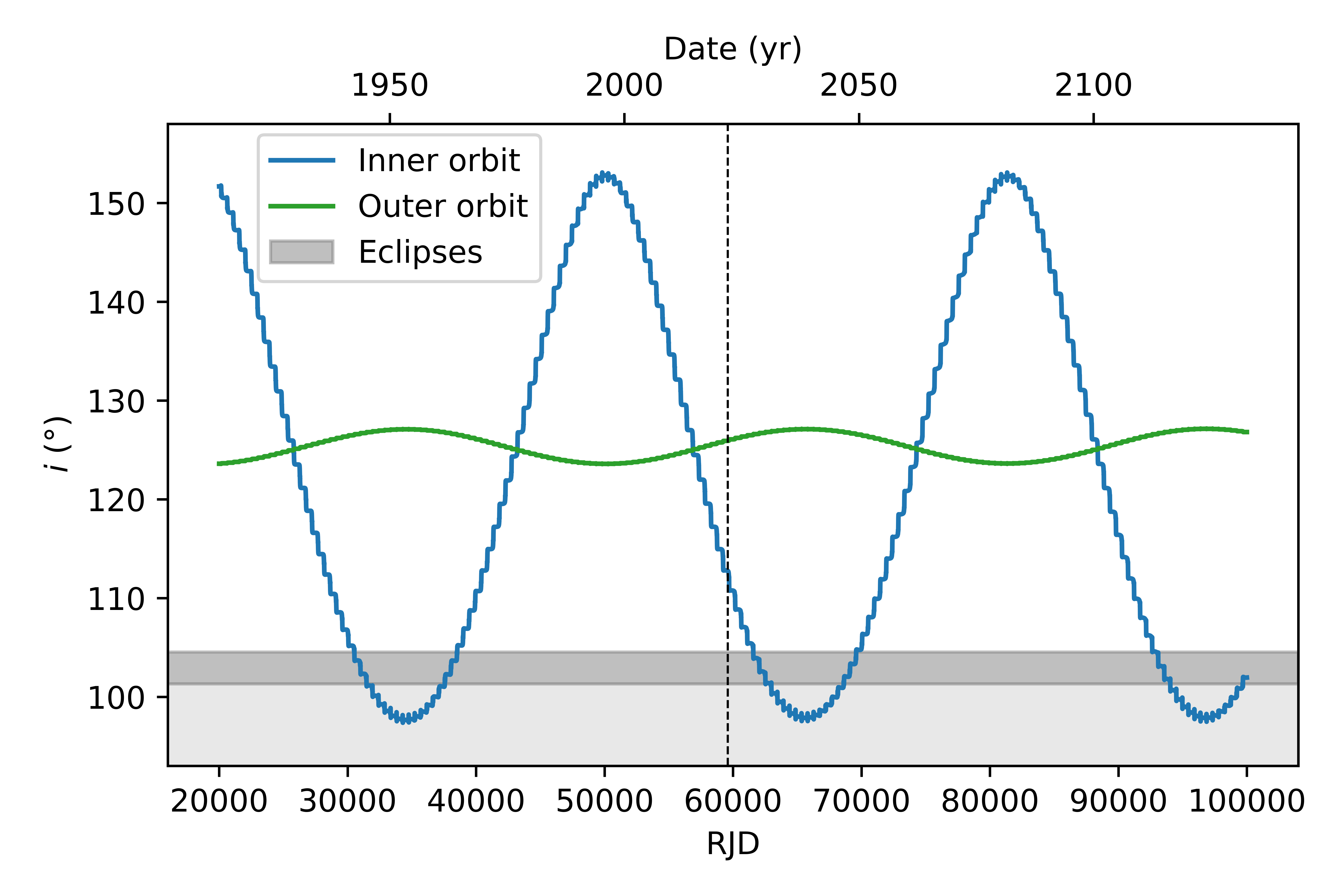}
  \caption{Evolution of inclination of the inner and outer orbits over slightly more than two centuries (the lower horizontal axis expresses time in the reduced Julian date (RJD), the upper axis translates it into the calendar date). Both oscillate with a period of 85~years: the full amplitude of $i_{\rm in}$ variation reaches nearly $60^\circ$; the effect on $i_{\rm out}$ is an order of magnitude smaller. This is a consequence of a simple regular precession of inner and outer orbit angular momentum about the conserved total of the whole system (Sect.~\ref{s:dyn}). The minimum value of $i_{\rm in}$ guarantees eclipses of the inner binary (light grey zone). The dark grey zone shows the range of inclinations for which the eclipses could possible start, based on the stellar radii estimates in Sect.~\ref{s:models} (in this case the maximum values of radii are used). The dashed vertical line denotes the epoch RJD 59600 for which the osculating elements are defined.} 
\label{fig:inclination2}
\end{figure}

\begin{figure}
\centering
 \includegraphics[scale=0.6]{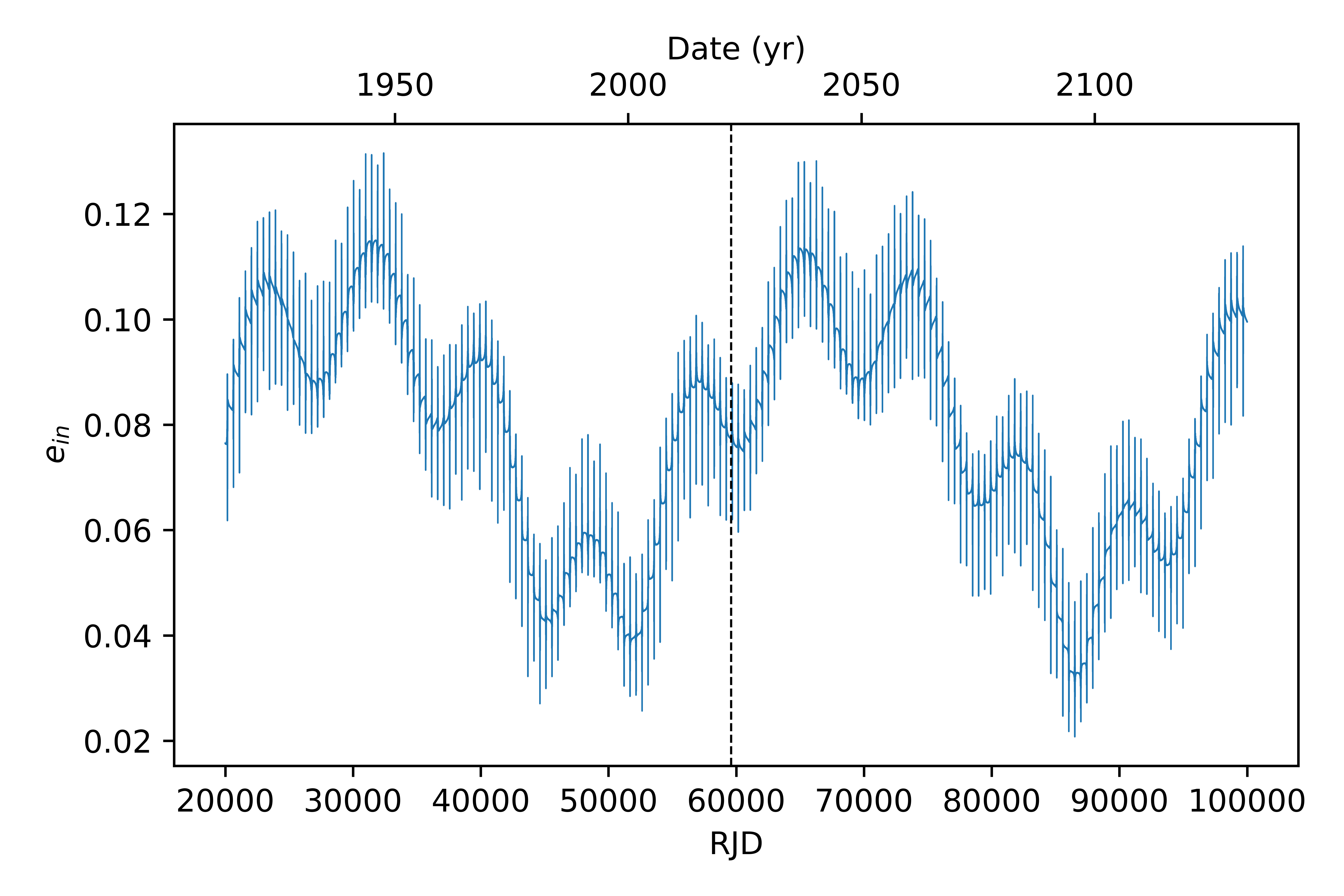}
  \caption{Evolution of the inner orbit eccentricity $e_{\rm in}$, dominated by the secular variation contributed by two principal terms of $23$ and $105$~yr periods. They are caused by the quadrupole and octupole coupling of the inner and outer orbits, respectively (Sect.~\ref{s:dyn}). Their full amplitudes of $\sim 0.05$ and $0.03$ are significant; the variations are readily detected using available RVs. The $e_{\rm in}$ value keeps increasing towards the next decade, and its $\sim 0.1$ value should also be independently measured by photometric observations of eclipses.}
\label{fig:eccentricity2}
\end{figure}

\begin{figure}
\centering
 \includegraphics[scale=0.6]{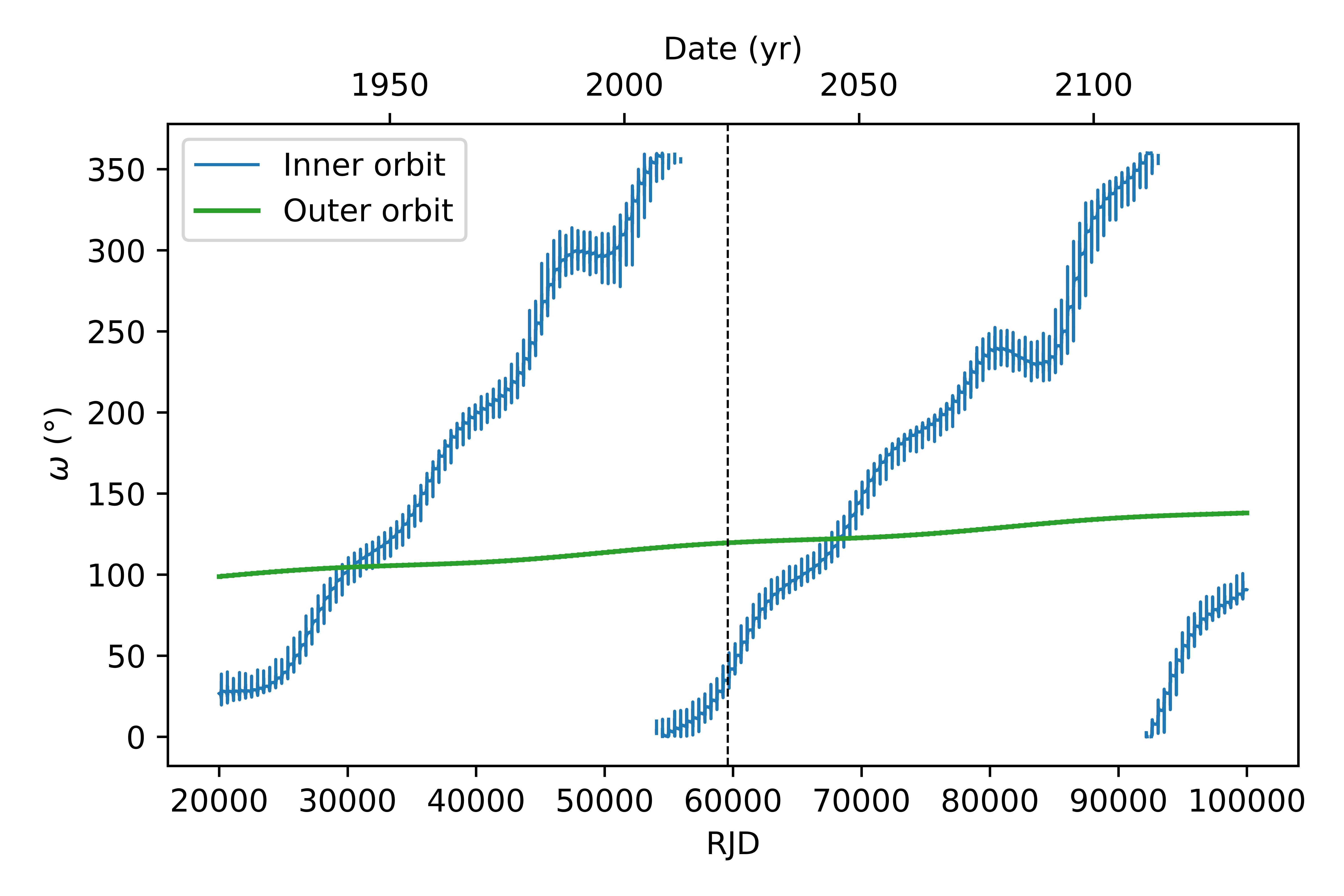}
  \caption{Evolution of argument of pericentre $\omega$ of the inner and outer orbits over slightly more than two centuries. Both angles circulate with the mean periods of $100$~yr for the inner orbit and around $1650$~yr for the outer orbit. Although rather small, the steady drift rate of $0.175~^\circ$ yr$^{-1}$ of $\omega_{\rm out}$ is revealed by the corresponding drift of the long axis of the projected orbit onto the sky plane required to fit the precise interferometric observations (Fig.~\ref{fig:astrometric-orbit}).}
\label{fig:argperi}
\end{figure}

We used the nominal parameters of our PHOEBE solution from Tables~\ref{tab:Phoebe-sol} and \ref{tab:Phoebe-sol2} to extend the prediction from the N-body model to a timespan of 40000 days (more than 100 years) both into the future and the past. Figures~\ref{fig:inclination2} to \ref{fig:argperi} show the temporal evolution of several orbital elements of both orbits from RJD 20000 (year 1913) until RJD \num{100 000} (year 2132). We focus on those that are of direct relevance to the observations. A common feature of all osculating orbital elements is sudden impulse-like changes every 470 days caused by the periastron passage of component C.

\paragraph{Inclination.}
Figure~\ref{fig:inclination2} shows that the inclinations of both orbits periodically change in counter-phase with a period of around 85 years. Between 1999 and 2023, the $i_{\rm in}$ of the binary changed by nearly $40^\circ$, directly affecting the amplitude of the RV curve over the 6~d period of the inner orbit. Without this change, the observations could not have been fit. The more subtle effect concerns the geometry of the outer orbit projected onto the sky plane which also depends on $i_{\rm out}$. Here, the change is smaller because the outer orbit holds a dominant share of the angular momentum of the system (Sect.~\ref{s:dyn}), yet the constant outer orbit is not compatible with the interferometric data.

\paragraph{Eclipses.}
Interestingly, the inner orbit is currently evolving towards a configuration in which its inclination will be low enough to allow for eclipses of the binary. Since the radii estimated from the stellar evolution model are not very precise yet, the inclination values for which grazing eclipses may start to occur can be anywhere between \ang{101.3} and \ang{104.5} (see the dark grey zone in Fig.~\ref{fig:inclination2}). The inner orbit will reach these inclinations sometime between RJDs 61600 to 62900, which corresponds to the July 2027 and the February 2031. In the minimal scenario the eclipses will last $\sim 17$~years. The lowest value of $i_\mathrm{in, min} \simeq \ang{97.5}$ will occur around RJD 65500 (year 2038). At that moment in time, the brightness decrease of the system during the primary minimum will be around 5\% or \SI{0.05}{\mag} and 0.7\% or \SI{0.007}{\mag} in the secondary minimum.
In passing, we note that HD~152246 appeared in the field of view in five TESS sectors, the last in May 2026 (Sector~103). We analysed the signal of this source in all sectors, but -- as expected from our model -- no signs of eclipses or other periodic light variations were detected in any of them. The nearest past period of eclipses started in the mid 1940s and lasted until the early 1960s. Unfortunately, we did not find evidence of them in available archival sources.

\paragraph{Eccentricity.}
The outer orbit eccentricity $e_{\rm out}$ is fairly stable and its mean value remains nearly constant over the two centuries period. The most noticeable perturbation is the punctuated 'flaring' by $\sim (0.002-0.003)$ at pericentre passages and a small secular variation with an amplitude of $\sim0.0001$ and period of $\sim41$~yr. The latter effect is triggered by the octupole coupling of the inner and outer orbits. The stability of the outer-orbit eccentricity is connected to its dominant share of the conserved total angular momentum of the system.

The inner orbit eccentricity $e_{\rm in}$ exhibits more significant variations (see Fig.~\ref{fig:eccentricity2}). Apart from small spikes with amplitudes of $\sim 0.01$ near the outer orbit periastron passage, $e_{\rm in}$ also changes on two other timescales and oscillates between $\sim~0.04$ and $\sim~0.11$ over a cycle lasting $105$ years. This behaviour is explained using the
perturbation theory in Sect.~\ref{s:dyn}. The inner eccentricity oscillations are obviously essential to fit the RV data. Between 2000 and 2023, $e_{\rm in}$ increased by $\sim 0.05$ and will
continue to increase over the next decade or so. This trend is easily testable using the future accurate RV measurements and photometry of eclipses.

Although the argument of periastron of the inner orbit precesses at an irregular rate, it completes a full circulation once in about 100 years, see Fig.~\ref{fig:argperi}. During the whole time covered by our PHOEBE model, the rate of outer orbit periastron precession is very close to a constant value of \ang{0.175} yr$^{-1}$, which corresponds to a precession period of about 1650 years if the constant drift rate also applies to the extrapolated epochs. Even though the precession rate is quite small, its effect on the outer orbit can already be clearly detectable after a few years of observations. Together with a slight inclination change, the pericentre drift explains why in Fig.~\ref{fig:astrometric-orbit} the astrometric orbit inferred from the interferometric observations has rotated by a small angle of $\sim\ang{1.5}$.

\section{Long-term evolution of HD~152246 triple}\label{s:dyn}
The perturbation calculus applied to the three-body problem
has been considered in the motion of triple stellar systems since the founding papers by \citet{brown1936a,brown1936b,brown1936c} who borrowed the centuries-long analysis of the lunar theory to describe effects caused by the third component in the motion of the inner binary. These results have been extended to describe mutual perturbative effects in both the inner and outer orbits by \citet{har1968,har1969} and \citet{sod1975,sod1982,sod1984}, with more papers published in the last two decades or so \citep[e.g.][]{ford2000,bv2015,will2017,tre2023}. Here, we use some of these results to understand key features in the dynamics of HD~152246 outlined in Sect.~\ref{s:evol}.

In the previous sections, we used the observer-defined reference system ${\cal S}$ to analyse the collected spectroscopic and interferometric data. In this frame, the direction to the observer is aligned with the z axis and the xy plane is tangential to the sky. However, proper dynamics of a triple system is not related to an observer, and a natural choice of the reference frame to describe its key features differs from ${\cal S}$.
Indeed, assuming the system is isolated, it is the total 
angular momentum~${\bf G}$ that defines the preferred direction in space. Making the z axis aligned with ${\bf G}$, and the xy axes arbitrarily oriented in the plane perpendicular to ${\bf G}$ (causing only a symmetry angle indefiniteness in the orientation of the x axis, irrelevant for the discussion in this section) defines a new reference system ${\cal S}'$ often termed
the Laplace frame. In this work, we neglect the rotational angular
momentum of the three stars and assume that the total angular momentum is composed of the orbital 
angular momenta of the inner and outer orbits; thus ${\bf G}={\bf G}_{\rm in}+{\bf G}_{\rm out}$. 
For reference, we note that $G_{\rm out}/G_{\rm in}=\sqrt{M_{\rm tot} a_{\rm out}(1-
e_{\rm out}^2)}/\sqrt{{M_{\rm in} a_{\rm in}(1-e_{\rm in}^2)}}
\simeq 15$ (where $M_{\rm in}=M_{\rm A}+M_{\rm B}$ is the total mass of the inner binary); namely the outer orbit angular momentum ${\bf G}_{\rm out}$ dominates the contribution to ${\bf G}$. In what follows, we focus on the long-term dynamics of HD~152246 characterised by the apse and node timescales using the terminology originating again in Brown's work.  

Transforming the coordinates of the HD 152246 triple to the
Laplace system ${\cal S}'$, one readily finds that the ${\bf G}_{\rm in}$ and ${\bf G}_{\rm out}$ vectors undergo a familiar steady precession about ${\bf G}$ with a period of $85$~yr (in the observer frame ${\cal S}$, this simple motion results in the variation in the inclination $i_{\rm in}$ of the binary and $i_{\rm out}$ of the outer orbit with the same period,
Fig.~\ref{fig:inclination2}). 
More precisely, the vectors ${\bf G}_{\rm in}$ and ${\bf G}_{\rm out}$ roll on the conical surfaces with mean opening angles of $J_{\rm in}=27.56^\circ \pm 0.7^\circ$ (inner orbit) and $J_{\rm out}
=1.76^\circ\pm 0.04^\circ$ (outer orbit), keeping their mean mutual inclination of $J=29.3^\circ\pm 0.7^\circ$ preserved \citep[see, e.g. Fig.~1 in][]{sod1975}. The way in which $J$ partitions to $J_1$ and $J_2$ follows from simple geometric rules: $J=J_1+J_2$ and $G_1\sin J_1=G_2\sin J_2$.
Apart from the general precession in space, the quadrupole and octupole interaction between the two orbits also trigger a small nutational wobble about the exact conic surface. The associated amplitudes are $\simeq 0.2^\circ$ in $J_{\rm in}$ and only $0.02^\circ$ in $J_{\rm out}$, respectively.

\begin{figure*}[t]
\includegraphics[width=0.95\textwidth]{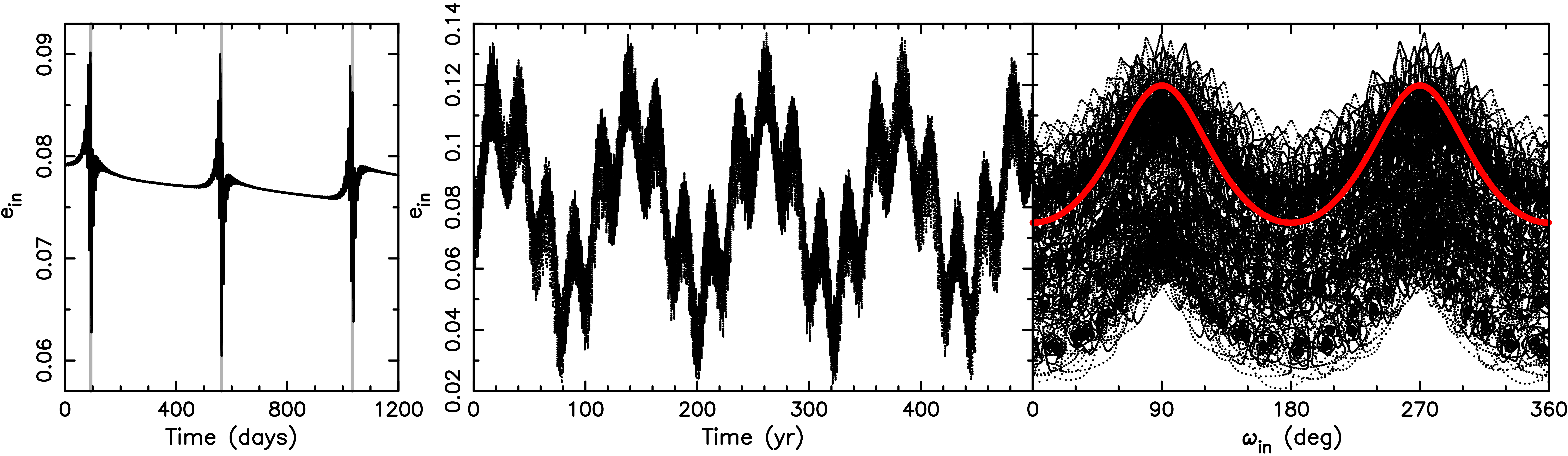}
 \caption{Osculating eccentricity $e_{\rm in}$ of the HD~152246 inner binary as a function of time over: (i) the $P_{\rm out}$ timescale (left panel), and (ii) the apse-node timescales (middle panel; origin of time at MJD 59600.0). The $P_{\rm out}$-period effects are dominated by the perturbation caused by the third component C during its passage through pericenter (indicated by vertical grey lines) and have a time-localized, impulse character. This is because of large value of the outer orbit eccentricity $e_{\rm out}\simeq 0.748$. The secular effects have a more regular character, which may be described by the Fourier decomposition with basically two terms of $105$ and $23$~yr periods (see the main text). Right panel: Correlated secular evolution of $e_{\rm in}$ and the argument of pericentre $\omega_{\rm in}$ in the Laplace reference system ${\cal S}'$. The simple sinusoidal character illustrated by the red line follows from the quadrupole interaction of the inner and outer orbits. Dispersion in the $e_{\rm in}$ coordinate is caused by the contribution of the octupole interaction, which is large due to the small value of the inner binary mass parameter $q_{\rm in} \simeq 0.216$. The octupole coupling depends on the phase of the outer orbit pericentre expressed by its argument $\omega_{\rm out}$. Because periods of precession of $\omega_{\rm in}$ and $\omega_{\rm out}$ are not commensurable, the orbital evolution is not a closed curve in the $(e_{\rm in},\omega_{\rm in})$ plane.}
 \label{f1_dyn}
\end{figure*}

The dynamics of pericenters of the two orbits is more complicated and usually less stable. The arguments of pericenter $\omega_{\rm in}$ and $\omega_{\rm out}$ of the inner and outer orbits steadily precess with the mean periods of $46$ and $82$~yr \citep[fairly well approximated by the corresponding lines in Eq.~(18) of][]{sod1975}. These timescales are then reflected in the dynamics of their
eccentricities $e_{\rm in}$ and $e_{\rm out}$. For example, one easily finds that the dominant contribution to the change in the inner eccentricity $e_{\rm in}$ is given by \citep[see, e.g.][]{har1968,sod1975,sod1984,will2017}
\begin{itemize}
 \item the quadrupole coupling of the inner and outer orbits resulting in
  \begin{equation}
   \frac{de_{\rm in}}{dt}\sim \frac{e_{\rm in}\eta_{\rm in}}{\eta_{\rm out}^3}\sin^2 J \sin( 2 \omega_{\rm in}),
  \end{equation}
 \item and the octupole coupling of the inner and outer orbits resulting in
  \begin{equation}
   \frac{de_{\rm in}}{dt}\sim \frac{e_{\rm out}\eta_{\rm in}}{\eta_{\rm out}^5}
    \left(1+10\cos J-15 \cos^2J\right)\cos^2 \frac{J}{2}\sin(\omega_{\rm in}-\omega_{\rm out}),
  \end{equation}
\end{itemize}
where $\eta_{\rm in} \equiv \sqrt{1-e_{\rm in}^2}$ and $\eta_{\rm out} \equiv \sqrt{1-e_{\rm out}^2}$. As a result, the principal periods observed in the time series of $e_{\rm in}$ are (i) $23$~yr, corresponding to frequency $2\dot{\omega}_{\rm in}$, and (ii) $105$~yr, corresponding to the frequency $\dot{\omega}_{\rm in}-\dot{\omega}_{\rm out}$ (middle panel of Fig.~\ref{f1_dyn} and Fig.~\ref{fig:eccentricity2}). In the absence of the octupole coupling, the quadrupole interaction would result in a close correlation of $e_{\rm in}$ and $\omega_{\rm in}$ given by conservation of the secular potential energy
\begin{equation}
    U_2\sim (2+3e_{\rm in}^2)(3\cos^2J-1)+15e_{\rm in}^2\sin^2J \cos 2\omega_{\rm in} \,,
\end{equation}
and
\begin{equation}
   G_{{\rm in},z}\sim\eta_{\rm in}\cos J \,, 
\end{equation}
the $z$ component of the angular momentum ${\bf G}_{\rm in}$.
However, the significant contribution of the octupole interaction (promoted by the large difference between the masses of the two stars in the binary) weakens this correlation by making it smeared over a range of $e_{\rm in}$ values for a given argument of the pericentre $\omega_{\rm in}$ (right panel in Fig.~\ref{f1_dyn}).

Finally, it can be easily verified that the pericentre of the outer orbit projected onto the sky plane of the observer frame ${\cal S}$ precesses with a mean frequency of $\dot{\omega}_{\rm out}-\dot{\Omega}$, where $\Omega$ denotes longitude of the common nodal line of the inner and outer orbits in the Laplace frame. The associated period is $\sim 2000$~yr, well approximated by Eq.~(36) in \citet{sod1975} due to the quadrupole interaction between the inner and outer orbits. However, there are additional periodic terms that contribute to the projection of the orbital plane of the outer orbit onto the sky plane, implying that the precession rate is not constant but varies between basically zero and $\sim 0.6~^\circ$~yr$^{-1}$. The drift rate currently observed from the fitting of the interferometric data, about $0.175~^\circ$~yr$^{-1}$ (Fig.~\ref{fig:argperi}), is close to its mean value.

\paragraph{Stability.}
While the principal features of the short-term dynamics (a timescale of centuries) may be readily understood by basic tools of the perturbation theory, those of the long-term dynamics (millions of years, comparable to the lifetime of the system) require numerical experiments. Only such simulations can provide us with information about the stability of the HD 152246 triple configuration
\citep[see also][]{he2018,vynatheya2022}. Having this goal in mind, we conducted two sets of simulations.

\begin{figure}[t]
\includegraphics[width=0.47\textwidth]{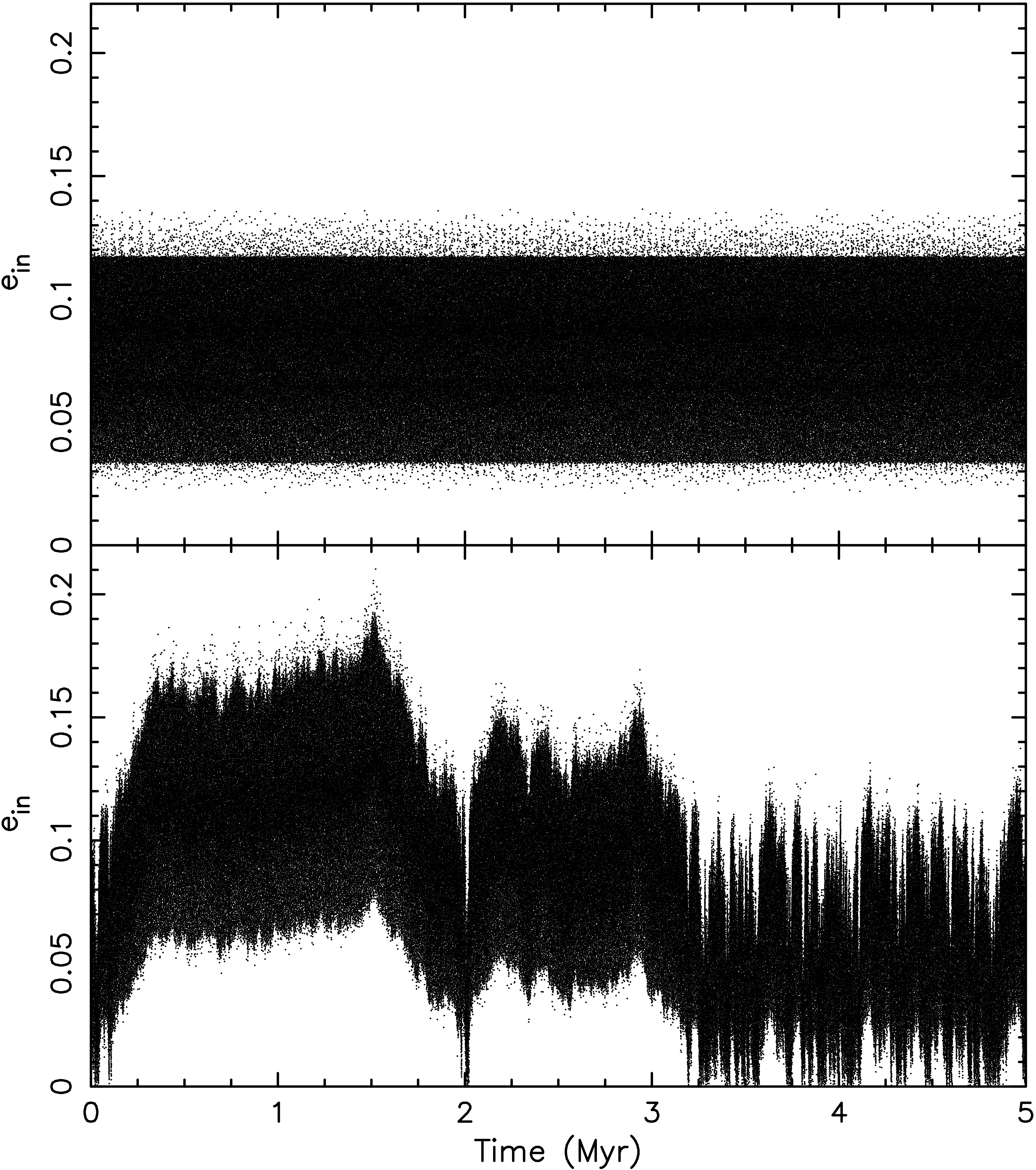}
 \caption{Long-term evolution of $e_{\rm in}$ over $5$~Myr timespan (comparable to the estimated age of the HD 152246 system). Top panel: Nominal orbital solution as inferred from the available observations. Bottom panel: One of the close orbital clones whose initial orbital and mass parameters are within the formal sigma hyper-ellipsoid inferred by the data. In this case, $e_{\rm in}$ exhibits an irregular evolution, although the whole system is still stable.}
 \label{f2_dyn}
\end{figure}

First, we considered the evolution of systems whose initial conditions are located in the immediate vicinity of the nominal (best-fit) orbital configuration of the system. In particular, we chose the initial conditions of the nominal solution and 30 close clone variants sampling the formal uncertainty hyper-ellipsoid as provided by the MCMC procedure of the observation fit. The initial epoch of the simulation was MJD 59600.0. We used the Burlisch-Stoer integration method \citep[e.g.][]{nr2007} to propagate Cartesian orbital state vectors of the inner and outer orbits (in the Jacobi system of coordinates). To ensure the required tight accuracy of the results, we used a short timestep of $0.05$~days and propagated the orbital evolution for $5$ million years.

All close variants of the HD 152246 orbital architecture were found to be structurally stable over the million-year timescale. The semi-major axes $a_{\rm in}$ and $a_{\rm out}$ do not display any drifts or irregular evolution, exhibiting basically short-period oscillations about their mean values. However, about half of the propagated systems show signs of irregularity in the evolution of the orbital eccentricities. An example of the $e_{\rm in}$ behaviour is shown in Fig.~\ref{f2_dyn}. The top panel shows the stable case of the nominal orbit, while the bottom panel illustrates one of the cases with a chaotic evolution of $e_{\rm in}$. On the million-year timescale this behaviour does not result in the overall instability of the system, but on quite longer timescales it could hypothetically lead to a split of the binary and third component.

\begin{figure}[t]
\includegraphics[width=0.47\textwidth]{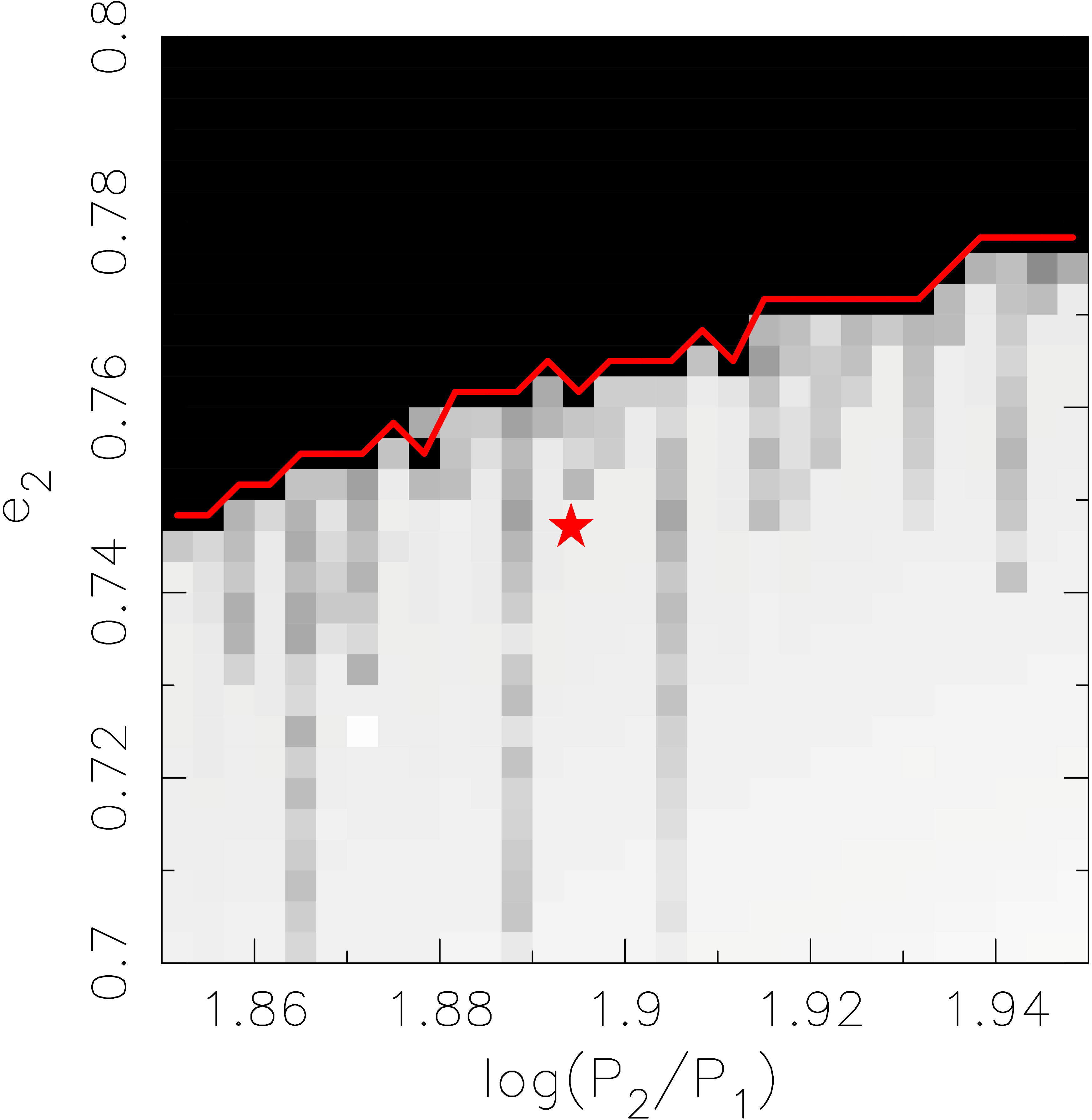}
 \caption{Measure of HD 152246 stability in the $(\log(P_{\rm out}/P_{\rm in}),e_{\rm out})$ space: all initial parameters of $961=31\times 31$ orbital evolutions are equal to those of the nominal solution of the system, except for the $P_{\rm out}$
 and $e_{\rm out}$ values ranging the intervals shown by the plot. The grey-scale coding indicates the orbital stability. Solutions with the initial conditions in the black region resulted in a split of the triple system within $< 5$~Myr. These systems would be violently unstable. The grey-scale in the remaining part of the plot measures the degree of weak instability given by the maximum value $e_{\rm in}^{\rm max}$, attained by the binary's eccentricity $e_{\rm in}$ during the $5$~Myr time interval (see the main text). The location of the true HD~152246 system, shown by the red star, is very close to the overall instability whose border is shown by the red curve.}
 \label{f3_dyn}
\end{figure}

\paragraph{Instability boundary.}
In order to further explore the stability state of the HD 152246, we conducted a second series of simulations. In this case, we considered the initial orbital parameters of the nominal solution for HD 152246 in MJD 59600.0 as inferred in Sect.~\ref{s:phoebe}.
Individual runs differed by only two parameters that we varied over a limited interval of values: (i) preserving $P_{\rm in}$, we varied $P_{\rm out}$ such that $\log(P_{\rm out}/P_{\rm in})$ span the interval $(1.85,1.95)$, and (ii) we varied the value of $e_{\rm out}$ in between the values $0.7$ and $0.8$. Obviously, this is a very simple approach, but it may give us an idea of how far from the true orbital configuration of HD~152246 the unstable solutions are. We performed $961$ simulations, selecting $\log(P_{\rm out}/P_{\rm in})$ and $e_{\rm out}$ uniformly within the indicated interval of values ($31$ in each of the two values). We used the same integrator as above and set the maximum  integration time to $5$~Myr.

We observed two possible outcomes of the experiment. The propagated systems may split before reaching the terminal time $5$~Myr, indicating a fundamental instability for such an initial combination of $\log(P_{\rm out}/P_{\rm in})$ and $e_{\rm out}$. Not surprisingly, this typically occurred for small $\log(P_{\rm out}/P_{\rm in})$ and large $e_{\rm out}$ values tested. For systems that reached the final epoch of $5$~Myr, we recorded the maximum value $e_{\rm in}^{\rm max}$ of $e_{\rm in}$ attained during the simulation.
For instance, this value would be $e_{\rm in}^{\rm max}\sim 0.132$ in the case of the nominal solution of HD~152246 (top panel of Fig.~\ref{f2_dyn}) or $e_{\rm in}^{\rm max}\sim 0.21$ for the clone solution shown on the bottom panel in Fig.~\ref{f2_dyn}. The elevated values $e_{\rm in}^{\rm max}$ above the floor set by $\simeq 0.132$ indicate a route to the instability, although one not yet reached within the limited timespan of the evolution.

The results are shown in Fig.~\ref{f3_dyn}. The unstable solutions are located in the region denoted by black cells. Most simulations with $e_{\rm out}\simeq 0.8$ split in only a few thousand years, indicating a violent instability. This region is terminated by the red line, below which the propagated system survived $2$~Myr of simulation. However, some of those near the red-border exhibited excursions to large $e_{\rm in}^{\rm max}$ values (the degree of grey coding of cells is proportional to $\propto (e_{\rm in}^{\rm max}-0.13)/(1-0.13)$). Therefore, darker regions exhibit more significant chaoticity and a potential route to instability on a longer timescale. Finally, the nominal values of the parameters of HD 152246 are shown by the red star roughly in the middle of the figure. 
Confirming the stability of the HD~152246 configuration, the take-away message from this numerical experiment is its close proximity to the unstable solution. For example, a $\sim 0.01$ increase in $e_{\rm out}$ while keeping the other parameters fixed would not allow the system to survive. This has interesting implications for the formation channel of these massive star triple systems. If the stars were formed in a common disk, they were likely forced to migrate to a more compact configuration \citep{toko2021}. Migrating outer components can induce instability that leads to ejections and leaves behind hierarchical systems with eccentric and misaligned orbits. Thus the current state of HD~152246 could be caused by this chaotic phase.

\section{Conclusions}\label{s:concl}
The main results of this paper can be summarised as follows.

\begin{itemize}
 \item With $P_{\rm out}/P_{\rm in}\simeq 78.4$, HD~152246 is among the most compact triple systems known today \citep{toko2021}. It is subject to a significant dynamical evolution already on a decadal timescale (this is partly due to very large outer-orbit eccentricity, $e_{\rm out}~\simeq~0.75$).
  
 \item Well-detected effects of mutual interaction of the inner and outer orbits provide a wealth of additional constraints on the system parameters. As a result, accurate spectroscopic and interferometric observations over more than two decades allowed us to determine major physical parameters (masses of all three components, including the cooler star in the inner binary whose spectral lines are yet to be detected) and the complete orbital architecture of the inner and outer orbits.
  
 \item Extrapolation of our HD~152246 dynamical model implies that the inner binary will become eclipsing in less than five years, which will complete the fundamental portfolio of observational datasets. These photometric data will allow us to determine the radii of both stars in the inner binary.
\end{itemize}

Taking the PHOEBE solution as the primary reference, HD~152246 consists of a rapidly rotating O-type star with $18.05\pm 0.20$~$\Msun$, while the inner binary consists of a heavier star with $15.38\pm 0.21$~$\Msun$ and a lighter component with $3.309\pm 0.041$~$\Msun$. Their mass ratio $q_{\rm in}=0.2162 \pm 0.0022$ is at the lower end, but is not unusual for binaries containing massive stars \citep[e.g.][]{off2023}. Such a low $q_{\rm in}$ value promotes strong octupole gravitational coupling of the inner and outer orbits, which -- aside from perturbation due to the quadrupole interaction -- provides independent dynamical effects that help to find a unique solution of the system's parameters. 

Based on our estimate of the radius of component A and its measured $v_r \sin i$, its maximum possible rotational period is only 6.005~d (assuming that the inclination of the rotational axis is \ang{90}, which is unlikely). The heavier component in the inner binary is thus almost certainly not rotationally synchronised.

The HD~152246 system is marginally stable, at least over the $\sim5$ Myr timescale of its estimated age. The mean orbital planes of both orbits exhibit a steady precession in the direction of the total angular momentum, preserving their mutual inclination value of $\simeq 29.3^\circ$. This large orbital misalignment promotes significant changes in the sky-plane inclination of the inner binary, which will suitably result in onset of eclipses within a few years. Our solution for the eccentricity of the outer orbit, $e_{\rm out}=0.7484\pm 0.0008$, corrects the previously published larger value 0.86 \citep{Nasseri2014}.
Still, our numerical simulations show that the system is on the brink of instability. This supports its formation by direct collapse assisted by mutual gravitational interactions \citep[e.g.][]{toko2021}. An alternative, but perhaps less likely, possibility is formation in a massive disk with a subsequent perturbation by close encounters with other massive systems of the natal NGC~6231 cluster, prior to leaving its central zone containing massive stars.

\begin{acknowledgements}
This research is based on spectra from the echelle spectrographs CHIRON at the Cerro Tololo Inter-American Observatory, HERCULES at the University of Canterbury Mount John Observatory, BESO at Cerro Armazones and the observations collected at the European Southern Observatory under ESO programmes 68.D-0095(A), 69.D-0381(A), 71.D-0369(A), 073.D-0609(A),  075.D-0061(A), 076.D-0294(A), 077.D-0146(A), 077.D-0635(A), 079.D-0718(A), 081.D-2008(B), 083.D-0589(B), 086.D-0997(B), 087.D-0946(A), 089.D-0975(A), 093.D-0673(C), 093.D-0673(A), 092.D-0015(A), 5100.D-0721(F), 109.23HT.002. We acknowledge the use of programmes KOREL, written by Petr Hadrava, and reSPEFO, written by Adam Harmanec. This research has made use of the Jean-Marie Mariotti Center Optical Interferometry Database\footnote{OIDB available at \url{http://oidb.jmmc.fr}.}. This research has made use of NASA's Astrophysics Data System Bibliographic Services and the SIMBAD database, operated at CDS, Strasbourg, France. The work of DV and MB was supported by the Czech Science Foundation (grant 25-16507S). The authors thank the referee for their suggestions which helped to improve the original manuscript.
\end{acknowledgements}

\bibliographystyle{aa}
\bibliography{references}

@ARTICLE{postnov2014,
       author = {{Postnov}, Konstantin A. and {Yungelson}, Lev R.},
        title = "{The Evolution of Compact Binary Star Systems}",
      journal = {Living Reviews in Relativity},
         year = 2014,
        month = dec,
       volume = {17},
       number = {1},
          eid = {3},
        pages = {3},
          doi = {10.12942/lrr-2014-3},
archivePrefix = {arXiv},
       eprint = {1403.4754},
 primaryClass = {astro-ph.HE},
       adsurl = {https://ui.adsabs.harvard.edu/abs/2014LRR....17....3P}
}

@ARTICLE{naoz2016,
       author = {{Naoz}, Smadar},
        title = "{The Eccentric Kozai-Lidov Effect and Its Applications}",
      journal = {\araa},
         year = 2016,
        month = sep,
       volume = {54},
        pages = {441-489},
          doi = {10.1146/annurev-astro-081915-023315},
archivePrefix = {arXiv},
       eprint = {1601.07175},
 primaryClass = {astro-ph.EP},
       adsurl = {https://ui.adsabs.harvard.edu/abs/2016ARA&A..54..441N}
}

@BOOK{nr2007,
   author = {{Press}, W.~H. and {Teukolsky}, S.~A. and {Vetterling}, W.~T. and {Flannery}, B.~P.},
    title = "{Numerical Recipes: The Art of Scientific Computing}",
booktitle = {Cambridge University Press, Cambridge},
     year = 2007,
publisher = {Cambridge University Press, Cambridge}
}

@ARTICLE{christensen2022,
       author = {{Christensen}, Nelson and {Meyer}, Renate},
        title = "{Parameter estimation with gravitational waves}",
      journal = {Reviews of Modern Physics},
         year = 2022,
        month = apr,
       volume = {94},
       number = {2},
          eid = {025001},
        pages = {025001},
          doi = {10.1103/RevModPhys.94.025001},
archivePrefix = {arXiv},
       eprint = {2204.04449},
 primaryClass = {gr-qc},
       adsurl = {https://ui.adsabs.harvard.edu/abs/2022RvMP...94b5001C}
}

@ARTICLE{vynatheya2022,
       author = {{Vynatheya}, Pavan and {Hamers}, Adrian S. and {Mardling}, Rosemary A. and {Bellinger}, Earl P.},
        title = "{Algebraic and machine learning approach to hierarchical triple-star stability}",
      journal = {\mnras},
         year = 2022,
        month = nov,
       volume = {516},
       number = {3},
        pages = {4146-4155},
          doi = {10.1093/mnras/stac2540},
archivePrefix = {arXiv},
       eprint = {2207.03151},
 primaryClass = {astro-ph.SR},
       adsurl = {https://ui.adsabs.harvard.edu/abs/2022MNRAS.516.4146V}
}

@ARTICLE{claret2024,
       author = {{Claret}, A.},
        title = "{An approach to the effects of stellar rotation on the theoretical apsidal motion constants. Calculations from 0.40 M$_{☉}$ to 25.0 M$_{☉}$}",
      journal = {\aap},
         year = 2024,
        month = jul,
       volume = {687},
          eid = {A167},
        pages = {A167},
          doi = {10.1051/0004-6361/202449379},
       adsurl = {https://ui.adsabs.harvard.edu/abs/2024A&A...687A.167C}
}

@ARTICLE{claret2019,
       author = {{Claret}, A.},
        title = "{Updating the theoretical tidal evolution constants: Apsidal motion and the moment of inertia}",
      journal = {\aap},
         year = 2019,
        month = aug,
       volume = {628},
          eid = {A29},
        pages = {A29},
          doi = {10.1051/0004-6361/201936007},
archivePrefix = {arXiv},
       eprint = {1907.11538},
 primaryClass = {astro-ph.SR},
       adsurl = {https://ui.adsabs.harvard.edu/abs/2019A&A...628A..29C}
}

@ARTICLE{banyard2022,
       author = {{Banyard}, G. and {Sana}, H. and {Mahy}, L. and {Bodensteiner}, J. and {Villase{\~n}or}, J.~I. and {Evans}, C.~J.},
        title = "{The observed multiplicity properties of B-type stars in the Galactic young open cluster NGC 6231}",
      journal = {\aap},
         year = 2022,
        month = feb,
       volume = {658},
          eid = {A69},
        pages = {A69},
          doi = {10.1051/0004-6361/202141037},
archivePrefix = {arXiv},
       eprint = {2108.07814},
 primaryClass = {astro-ph.SR},
       adsurl = {https://ui.adsabs.harvard.edu/abs/2022A&A...658A..69B}
}

@ARTICLE{kuhn2017b,
       author = {{Kuhn}, Michael A. and {Getman}, Konstantin V. and {Feigelson}, Eric D. and {Sills}, Alison and {Gromadzki}, Mariusz and {Medina}, Nicol{\'a}s and {Borissova}, Jordanka and {Kurtev}, Radostin},
        title = "{The Structure of the Young Star Cluster NGC 6231. II. Structure, Formation, and Fate}",
      journal = {\aj},
         year = 2017,
        month = dec,
       volume = {154},
       number = {6},
          eid = {214},
        pages = {214},
          doi = {10.3847/1538-3881/aa9177},
archivePrefix = {arXiv},
       eprint = {1710.01731},
 primaryClass = {astro-ph.GA},
       adsurl = {https://ui.adsabs.harvard.edu/abs/2017AJ....154..214K}
}

@ARTICLE{kuhn2017a,
       author = {{Kuhn}, Michael A. and {Medina}, Nicol{\'a}s and {Getman}, Konstantin V. and {Feigelson}, Eric D. and {Gromadzki}, Mariusz and {Borissova}, Jordanka and {Kurtev}, Radostin},
        title = "{The Structure of the Young Star Cluster NGC 6231. I. Stellar Population}",
      journal = {\aj},
         year = 2017,
        month = sep,
       volume = {154},
       number = {3},
          eid = {87},
        pages = {87},
          doi = {10.3847/1538-3881/aa76e8},
archivePrefix = {arXiv},
       eprint = {1706.00017},
 primaryClass = {astro-ph.GA},
       adsurl = {https://ui.adsabs.harvard.edu/abs/2017AJ....154...87K}
}

@ARTICLE{sana2008,
       author = {{Sana}, H. and {Gosset}, E. and {Naz{\'e}}, Y. and {Rauw}, G. and {Linder}, N.},
        title = "{The massive star binary fraction in young open clusters - I. NGC 6231 revisited}",
      journal = {\mnras},
         year = 2008,
        month = may,
       volume = {386},
       number = {1},
        pages = {447-460},
          doi = {10.1111/j.1365-2966.2008.13037.x},
archivePrefix = {arXiv},
       eprint = {0707.2847},
 primaryClass = {astro-ph},
       adsurl = {https://ui.adsabs.harvard.edu/abs/2008MNRAS.386..447S}
}

@ARTICLE{sung2013,
       author = {{Sung}, Hwankyung and {Sana}, Hugues and {Bessell}, Michael S.},
        title = "{The Initial Mass Function and the Surface Density Profile of NGC 6231}",
      journal = {\aj},
         year = 2013,
        month = feb,
       volume = {145},
       number = {2},
          eid = {37},
        pages = {37},
          doi = {10.1088/0004-6256/145/2/37},
archivePrefix = {arXiv},
       eprint = {1211.4278},
 primaryClass = {astro-ph.SR},
       adsurl = {https://ui.adsabs.harvard.edu/abs/2013AJ....145...37S}
}

@INPROCEEDINGS{ma1999,
       author = {{Mardling}, R. and {Aarseth}, S.},
        title = "{Dynamics and Stability of Three-Body Systems}",
    booktitle = {The Dynamics of Small Bodies in the Solar System, A Major Key to Solar System Studies},
         year = 1999,
       editor = {{Steves}, Bonnie A. and {Roy}, Archie E.},
       series = {NATO Advanced Study Institute (ASI) Series C},
       volume = {522},
        month = jan,
        pages = {385},
       adsurl = {https://ui.adsabs.harvard.edu/abs/1999ASIC..522..385M}
}

@ARTICLE{ft2007,
       author = {{Fabrycky}, Daniel and {Tremaine}, Scott},
        title = "{Shrinking Binary and Planetary Orbits by Kozai Cycles with Tidal Friction}",
      journal = {\apj},
         year = 2007,
        month = nov,
       volume = {669},
       number = {2},
        pages = {1298-1315},
          doi = {10.1086/521702},
archivePrefix = {arXiv},
       eprint = {0705.4285},
 primaryClass = {astro-ph},
       adsurl = {https://ui.adsabs.harvard.edu/abs/2007ApJ...669.1298F}
}

@ARTICLE{cg1995,
       author = {{Claret}, A. and {Gimenez}, A.},
        title = "{Stellar models for a wide range of initial chemical compositions until helium burning. II. From X=0.63 to X=0.80, for Z=0.01.}",
      journal = {\aaps},
         year = 1995,
        month = dec,
       volume = {114},
        pages = {549},
       adsurl = {https://ui.adsabs.harvard.edu/abs/1995A&AS..114..549C}
}

@ARTICLE{ek1995,
       author = {{Eggleton}, Peter and {Kiseleva}, Ludmila},
        title = "{An Empirical Condition for Stability of Hierarchical Triple Systems}",
      journal = {\apj},
         year = 1995,
        month = dec,
       volume = {455},
        pages = {640},
          doi = {10.1086/176611},
       adsurl = {https://ui.adsabs.harvard.edu/abs/1995ApJ...455..640E}
}

@ARTICLE{he2018,
       author = {{He}, Matthias Y. and {Petrovich}, Cristobal},
        title = "{On the stability and collisions in triple stellar systems}",
      journal = {\mnras},
         year = 2018,
        month = feb,
       volume = {474},
       number = {1},
        pages = {20-31},
          doi = {10.1093/mnras/stx2718},
archivePrefix = {arXiv},
       eprint = {1710.04698},
 primaryClass = {astro-ph.SR},
       adsurl = {https://ui.adsabs.harvard.edu/abs/2018MNRAS.474...20H}
}

@ARTICLE{toko2021,
       author = {{Tokovinin}, Andrei},
        title = "{Architecture of Hierarchical Stellar Systems and Their Formation}",
      journal = {Universe},
         year = 2021,
        month = sep,
       volume = {7},
       number = {9},
          eid = {352},
        pages = {352},
          doi = {10.3390/universe7090352},
archivePrefix = {arXiv},
       eprint = {2109.09118},
 primaryClass = {astro-ph.SR},
       adsurl = {https://ui.adsabs.harvard.edu/abs/2021Univ....7..352T}
}

@ARTICLE{bar2022,
       author = {{Baronett}, Stanley A. and {Ferich}, Noah and {Tamayo}, Daniel and {Steffen}, Jason H.},
        title = "{Stellar evolution and tidal dissipation in REBOUNDx}",
      journal = {\mnras},
         year = 2022,
        month = mar,
       volume = {510},
       number = {4},
        pages = {6001-6009},
          doi = {10.1093/mnras/stac043},
archivePrefix = {arXiv},
       eprint = {2101.12277},
 primaryClass = {astro-ph.SR},
       adsurl = {https://ui.adsabs.harvard.edu/abs/2022MNRAS.510.6001B}
}

@INPROCEEDINGS{off2023,
       author = {{Offner}, S.~S.~R. and {Moe}, M. and {Kratter}, K.~M. and {Sadavoy}, S.~I. and {Jensen}, E.~L.~N. and {Tobin}, J.~J.},
        title = "{The Origin and Evolution of Multiple Star Systems}",
    booktitle = {Protostars and Planets VII},
         year = 2023,
       editor = {{Inutsuka}, S. and {Aikawa}, Y. and {Muto}, T. and {Tomida}, K. and {Tamura}, M.},
       series = {Astronomical Society of the Pacific Conference Series},
       volume = {534},
        month = jul,
        pages = {275},
          doi = {10.48550/arXiv.2203.10066},
archivePrefix = {arXiv},
       eprint = {2203.10066},
 primaryClass = {astro-ph.SR},
       adsurl = {https://ui.adsabs.harvard.edu/abs/2023ASPC..534..275O}
}

@ARTICLE{rit2022,
       author = {{Ritchie}, B.~W. and {Clark}, J.~S. and {Negueruela}, I. and {Najarro}, F.},
        title = "{A VLT/FLAMES survey for massive binaries in Westerlund 1. VIII. Binary systems and orbital parameters}",
      journal = {\aap},
         year = 2022,
        month = apr,
       volume = {660},
          eid = {A89},
        pages = {A89},
          doi = {10.1051/0004-6361/202142405},
archivePrefix = {arXiv},
       eprint = {2111.12463},
 primaryClass = {astro-ph.SR},
       adsurl = {https://ui.adsabs.harvard.edu/abs/2022A&A...660A..89R}
}

@ARTICLE{nar2025,
       author = {{Nardini}, F. and {Bodensteiner}, J. and {Sana}, H. and {Mahy}, L. and {Deshmukh}, K. and {Bowman}, D.~M.},
        title = "{Characterization of B-type stars in four young Galactic open clusters ─ I. Stellar content and binary properties}",
      journal = {\mnras},
         year = 2025,
        month = jul,
       volume = {540},
       number = {3},
        pages = {2009-2030},
          doi = {10.1093/mnras/staf809},
archivePrefix = {arXiv},
       eprint = {2505.08955},
 primaryClass = {astro-ph.SR},
       adsurl = {https://ui.adsabs.harvard.edu/abs/2025MNRAS.540.2009N}
}

@ARTICLE{sana2025,
       author = {{Sana}, H. and {Shenar}, T. and {Bodensteiner}, J. and {Britavskiy}, N. and {Langer}, N. and {Lennon}, D.~J. and {Mahy}, L. and {Mandel}, I. and {de Mink}, S.~E. and {Patrick}, L.~R. and {Villase{\~n}or}, J.~I. and {Dirickx}, M. and {Abdul-Masih}, M. and {Almeida}, L.~A. and {Backs}, F. and {Berlanas}, S.~R. and {Bernini-Peron}, M. and {Bowman}, D.~M. and {Bronner}, V.~A. and {Crowther}, P.~A. and {Deshmukh}, K. and {Evans}, C.~J. and {Fabry}, M. and {Gieles}, M. and {Gilkis}, A. and {Gonz{\'a}lez-Tor{\`a}}, G. and {Gr{\"a}fener}, G. and {G{\"o}tberg}, Y. and {Hawcroft}, C. and {H{\'e}nault-Brunet}, V. and {Herrero}, A. and {Holgado}, G. and {Izzard}, R.~G. and {de Koter}, A. and {Janssens}, S. and {Johnston}, C. and {Josiek}, J. and {Justham}, S. and {Kalari}, V.~M. and {Klencki}, J. and {Kub{\'a}t}, J. and {Kub{\'a}tov{\'a}}, B. and {Lefever}, R.~R. and {van Loon}, J. Th. and {Ludwig}, B. and {Mackey}, J. and {Ma{\'\i}z Apell{\'a}niz}, J. and {Maravelias}, G. and {Marchant}, P. and {Mazeh}, T. and {Menon}, A. and {Moe}, M. and {Najarro}, F. and {Oskinova}, L.~M. and {Ovadia}, R. and {Pauli}, D. and {Pawlak}, M. and {Ramachandran}, V. and {Renzo}, M. and {Rocha}, D.~F. and {Sander}, A.~A.~C. and {Schneider}, F.~R.~N. and {Schootemeijer}, A. and {Sch{\"o}sser}, E.~C. and {Sch{\"u}rmann}, C. and {Sen}, K. and {Shahaf}, S. and {Sim{\'o}n-D{\'\i}az}, S. and {van Son}, L.~A.~C. and {Stoop}, M. and {Toonen}, S. and {Tramper}, F. and {Valli}, R. and {Vigna-G{\'o}mez}, A. and {Vink}, J.~S. and {Wang}, C. and {Willcox}, R.},
        title = "{A high fraction of close massive binary stars at low metallicity}",
      journal = {Nature Astronomy},
         year = 2025,
        month = sep,
       volume = {9},
        pages = {1337-1346},
          doi = {10.1038/s41550-025-02610-x},
archivePrefix = {arXiv},
       eprint = {2509.12488},
 primaryClass = {astro-ph.SR},
       adsurl = {https://ui.adsabs.harvard.edu/abs/2025NatAs...9.1337S}
}

@ARTICLE{mb2024,
       author = {{Marchant}, Pablo and {Bodensteiner}, Julia},
        title = "{The Evolution of Massive Binary Stars}",
      journal = {\araa},
         year = 2024,
        month = sep,
       volume = {62},
       number = {1},
        pages = {21-61},
          doi = {10.1146/annurev-astro-052722-105936},
archivePrefix = {arXiv},
       eprint = {2311.01865},
 primaryClass = {astro-ph.SR},
       adsurl = {https://ui.adsabs.harvard.edu/abs/2024ARA&A..62...21M}
}

@ARTICLE{kob2014,
       author = {{Kobulnicky}, Henry A. and {Kiminki}, Daniel C. and {Lundquist}, Michael J. and {Burke}, Jamison and {Chapman}, James and {Keller}, Erica and {Lester}, Kathryn and {Rolen}, Emily K. and {Topel}, Eric and {Bhattacharjee}, Anirban and {Smullen}, Rachel A. and {Vargas {\'A}lvarez}, Carlos A. and {Runnoe}, Jessie C. and {Dale}, Daniel A. and {Brotherton}, Michael M.},
        title = "{Toward Complete Statistics of Massive Binary Stars: Penultimate Results from the Cygnus OB2 Radial Velocity Survey}",
      journal = {\apjs},
         year = 2014,
        month = aug,
       volume = {213},
       number = {2},
          eid = {34},
        pages = {34},
          doi = {10.1088/0067-0049/213/2/34},
archivePrefix = {arXiv},
       eprint = {1406.6655},
 primaryClass = {astro-ph.SR},
       adsurl = {https://ui.adsabs.harvard.edu/abs/2014ApJS..213...34K}
}

@ARTICLE{Hadrava1995,
       author = {{Hadrava}, P.},
        title = "{Orbital elements of multiple spectroscopic stars.}",
      journal = {\aaps},
         year = 1995,
        month = dec,
       volume = {114},
        pages = {393},
       adsurl = {https://ui.adsabs.harvard.edu/abs/1995A&AS..114..393H}
}

@INPROCEEDINGS{VOKOREL1,
       author = {{{\v{S}}koda}, P. and {Hadrava}, P.},
        title = "{Fourier Disentangling Using the Technology of Virtual Observatory}",
    booktitle = {Binaries - Key to Comprehension of the Universe},
         year = 2010,
       editor = {{Pr{\v{s}}a}, A. and {Zejda}, M.},
       series = {Astronomical Society of the Pacific Conference Series},
       volume = {435},
        month = dec,
        pages = {71},
}

@INPROCEEDINGS{VOKOREL2,
       author = {{{\v{S}}koda}, P. and {Hadrava}, P. and {Fuchs}, J.},
        title = "{VO-KOREL: A Fourier Disentangling Service of the Virtual Observatory}",
    booktitle = {From Interacting Binaries to Exoplanets: Essential Modeling Tools},
         year = 2012,
       editor = {{Richards}, Mercedes T. and {Huben{\'{y}}}, Ivan},
       volume = {282},
        month = apr,
        pages = {403-404},
}

@article{Nasseri2014,
	author = {{Nasseri}, A. and {Chini, R.} and {Harmanec, P.} and {Mayer, P.} and {Nemravov\'a, J. A.} and {Dembsky, T.} and {Lehmann, H.} and {Sana, H.} and {Le Bouquin, J.-B.}},
	title = {HD246: a new high-mass triple system  and its basic properties},
	doi = {10.1051/0004-6361/201424382},
	journal = {Astronomy \& Astrophysics},
	year = 2014,
	volume = 568,
	pages = {A94},
	month = jul,
}

@ARTICLE{Hadrava2004,
       author = {{Hadrava}, P.},
        title = "{KOREL - User's guide}",
      journal = {Publications of the Astronomical Institute of the Czechoslovak Academy of Sciences},
         year = 2004,
        month = jan,
       volume = {92},
        pages = {15-35},
}

@ARTICLE{Mardling2001,
       author = {{Mardling}, Rosemary A. and {Aarseth}, Sverre J.},
        title = "{Tidal interactions in star cluster simulations}",
      journal = {Monthly Notices of the Royal Astronomical Society},
         year = 2001,
        month = mar,
       volume = {321},
        pages = {398-420},
          doi = {10.1046/j.1365-8711.2001.03974.x},
}

@ARTICLE{Sterzik2002,
       author = {{Sterzik}, M.~F. and {Tokovinin}, A.~A.},
        title = "{Relative orientation of orbits in triple stars}",
      journal = {Astronomy \& Astrophysics},
         year = 2002,
        month = mar,
       volume = {384},
        pages = {1030-1037},
          doi = {10.1051/0004-6361:20020105},
}

@ARTICLE{Hubrig2023,
       author = {{Hubrig}, S. and {J{\"a}rvinen}, S.~P. and {Ilyin}, I. and {Sch{\"o}ller}, M. and {Jayaraman}, R.},
        title = "{Are magnetic fields universal in O-type multiple systems?}",
      journal = {Monthly Notices of the Royal Astronomical Society},
         year = 2023,
        month = jun,
       volume = {521},
       number = {4},
        pages = {6228-6246},
          doi = {10.1093/mnras/stad730},
}

@ARTICLE{LeBouqin2011,
       author = {{Le Bouquin}, J. -B. and {Berger}, J. -P. and {Lazareff}, B. and {Zins}, G. and {Haguenauer}, P. and {Jocou}, L. and {Kern}, P. and {Millan-Gabet}, R. and {Traub}, W. and {Absil}, O. and {Augereau}, J. -C. and {Benisty}, M. and {Blind}, N. and {Bonfils}, X. and {Bourget}, P. and {Delboulbe}, A. and {Feautrier}, P. and {Germain}, M. and {Gitton}, P. and {Gillier}, D. and {Kiekebusch}, M. and {Kluska}, J. and {Knudstrup}, J. and {Labeye}, P. and {Lizon}, J. -L. and {Monin}, J. -L. and {Magnard}, Y. and {Malbet}, F. and {Maurel}, D. and {M{\'e}nard}, F. and {Micallef}, M. and {Michaud}, L. and {Montagnier}, G. and {Morel}, S. and {Moulin}, T. and {Perraut}, K. and {Popovic}, D. and {Rabou}, P. and {Rochat}, S. and {Rojas}, C. and {Roussel}, F. and {Roux}, A. and {Stadler}, E. and {Stefl}, S. and {Tatulli}, E. and {Ventura}, N.},
        title = "{PIONIER: a 4-telescope visitor instrument at VLTI}",
      journal = {Astronomy \& Astrophysics},
         year = 2011,
        month = nov,
       volume = {535},
        pages = {A67},
          doi = {10.1051/0004-6361/201117586},
}

@ARTICLE{Prsa2016,
       author = {{Pr{\v{s}}a}, A. and {Conroy}, K.~E. and {Horvat}, M. and {Pablo}, H. and {Kochoska}, A. and {Bloemen}, S. and {Giammarco}, J. and {Hambleton}, K.~M. and {Degroote}, P.},
        title = "{Physics Of Eclipsing Binaries. II. Toward the Increased Model Fidelity}",
      journal = {\apjs},
         year = 2016,
        month = dec,
       volume = {227},
       number = {2},
          eid = {29},
        pages = {29},
          doi = {10.3847/1538-4365/227/2/29},
archivePrefix = {arXiv},
       eprint = {1609.08135},
 primaryClass = {astro-ph.SR},
       adsurl = {https://ui.adsabs.harvard.edu/abs/2016ApJS..227...29P}
}

@ARTICLE{Conroy2020,
       author = {{Conroy}, Kyle E. and {Kochoska}, Angela and {Hey}, Daniel and {Pablo}, Herbert and {Hambleton}, Kelly M. and {Jones}, David and {Giammarco}, Joseph and {Abdul-Masih}, Michael and {Pr{\v{s}}a}, Andrej},
        title = "{Physics of Eclipsing Binaries. V. General Framework for Solving the Inverse Problem}",
      journal = {\apjs},
         year = 2020,
        month = oct,
       volume = {250},
       number = {2},
          eid = {34},
        pages = {34},
          doi = {10.3847/1538-4365/abb4e2},
archivePrefix = {arXiv},
       eprint = {2006.16951},
 primaryClass = {astro-ph.SR},
       adsurl = {https://ui.adsabs.harvard.edu/abs/2020ApJS..250...34C}
}

@ARTICLE{Phoebe_multi,
       author = {{Bro{\v{z}}}, Miroslav and {Conroy}, Kyle E. and {Pr{\v{s}}a}, Andrej},
        title = "{Physics Of Eclipsing Binaries. VIII. Multiple systems}",
      journal = {arXiv e-prints},
         year = 2025,
        month = jun,
          eid = {arXiv:2506.20866},
        pages = {arXiv:2506.20866},
          doi = {10.48550/arXiv.2506.20866}
}

@ARTICLE{Phoebe_int,
       author = {{Bro{\v{z}}}, Miroslav and {Pr{\v{s}}a}, Andrej and {Conroy}, Kyle E. and {Opli{\v{s}}tilov{\'a}}, Al{\v{z}}b{\v{e}}ta and {Horvat}, Martin},
        title = "{Physics Of Eclipsing Binaries. VII. Interferometric module}",
      journal = {arXiv e-prints},
         year = 2025,
        month = jun,
          eid = {arXiv:2506.20865},
        pages = {arXiv:2506.20865},
          doi = {10.48550/arXiv.2506.20865}
}

@ARTICLE{Tamayo2020,
       author = {{Tamayo}, Daniel and {Rein}, Hanno and {Shi}, Pengshuai and {Hernandez}, David M.},
        title = "{REBOUNDx: a library for adding conservative and dissipative forces to otherwise symplectic N-body integrations}",
      journal = {\mnras},
         year = 2020,
        month = jan,
       volume = {491},
       number = {2},
        pages = {2885-2901},
          doi = {10.1093/mnras/stz2870}
}

@ARTICLE{Bailer-Jones2021,
       author = {{Bailer-Jones}, C.~A.~L. and {Rybizki}, J. and {Fouesneau}, M. and {Demleitner}, M. and {Andrae}, R.},
        title = "{Estimating Distances from Parallaxes. V. Geometric and Photogeometric Distances to 1.47 Billion Stars in Gaia Early Data Release 3}",
      journal = {\aj},
         year = 2021,
        month = mar,
       volume = {161},
       number = {3},
          eid = {147},
        pages = {147},
          doi = {10.3847/1538-3881/abd806}
}

@ARTICLE{Broz2026,
        author = {{Bro{\v{z}}}, M. and {Dole{\v{z}}al}, P. and {Vokrouhlick{\'y}}, D. and {Harmanec}, P. and {Barlow}, B. and {Bo{\v{z}}i{\'c}}, H. and {Labadie-Bartz}, J. and {Kuschnig}, R. and {Kallinger}, T. and {Matthews}, J. and {Mourard}, D.},
        title = "{Configuration of the {\ensuremath{\xi}} Tau system constrained by multi-technique observations}",
      journal = {\aap},
         year = 2026,
        month = jul,
       volume = {711},
          eid = {A297},
        pages = {A297},
          doi = {10.1051/0004-6361/202660047}
}

@ARTICLE{Nemravova2016,
       author = {{Nemravov{\'a}}, J.~A. and {Harmanec}, P. and {Bro{\v{z}}}, M. and {Vokrouhlick{\'y}}, D. and {Mourard}, D. and {Hummel}, C.~A. and {Cameron}, C. and {Matthews}, J.~M. and {Bolton}, C.~T. and {Bo{\v{z}}i{\'c}}, H. and {Chini}, R. and {Dembsky}, T. and {Engle}, S. and {Farrington}, C. and {Grunhut}, J.~H. and {Guenther}, D.~B. and {Guinan}, E.~F. and {Kor{\v{c}}{\'a}kov{\'a}}, D. and {Koubsk{\'y}}, P. and {K{\v{r}}{\'\i}{\v{c}}ek}, R. and {Kuschnig}, R. and {Mayer}, P. and {McCook}, G.~P. and {Moffat}, A.~F.~J. and {Nardetto}, N. and {Pr{\v{s}}a}, A. and {Ribeiro}, J. and {Rowe}, J. and {Rucinski}, S. and {{\v{S}}koda}, P. and {{\v{S}}lechta}, M. and {Tallon-Bosc}, I. and {Votruba}, V. and {Weiss}, W.~W. and {Wolf}, M. and {Zasche}, P. and {Zavala}, R.~T.},
        title = "{{\ensuremath{\xi}}Tauri: a unique laboratory to study the dynamic interaction in a compact hierarchical quadruple system}",
      journal = {\aap},
         year = 2016,
        month = oct,
       volume = {594},
          eid = {A55},
        pages = {A55},
          doi = {10.1051/0004-6361/201628860}
}

@ARTICLE{Lanz2003,
       author = {{Lanz}, Thierry and {Huben{\'{y}}}, Ivan},
        title = "{A Grid of Non-LTE Line-blanketed Model Atmospheres of O-Type Stars}",
      journal = {\apjs},
         year = 2003,
        month = jun,
       volume = {146},
       number = {2},
        pages = {417-441},
          doi = {10.1086/374373}
}

@ARTICLE{Schneider2014,
       author = {{Schneider}, F.~R.~N. and {Langer}, N. and {de Koter}, A. and {Brott}, I. and {Izzard}, R.~G. and {Lau}, H.~H.~B.},
        title = "{Bonnsai: a Bayesian tool for comparing stars with stellar evolution models}",
      journal = {\aap},
         year = 2014,
        month = oct,
       volume = {570},
          eid = {A66},
        pages = {A66},
          doi = {10.1051/0004-6361/201424286}
}

@ARTICLE{tre2023,
       author = {{Tremaine}, Scott},
        title = "{The Hamiltonian for von Zeipel-Lidov-Kozai oscillations}",
      journal = {\mnras},
         year = 2023,
        month = jun,
       volume = {522},
       number = {1},
        pages = {937-947},
          doi = {10.1093/mnras/stad1029},
}

@ARTICLE{bv2015,
       author = {{Breiter}, S. and {Vokrouhlick{\'y}}, D.},
        title = "{Secular motion in a hierarchic triple stellar system}",
      journal = {\mnras},
         year = 2015,
        month = may,
       volume = {449},
       number = {2},
        pages = {1691-1703},
          doi = {10.1093/mnras/stv361},
}

@ARTICLE{sod1975,
       author = {{Soderhjelm}, S.},
        title = "{The three-body problem and eclipsing binaries. Application to Algol and lambda Tauri.}",
      journal = {\aap},
         year = 1975,
        month = aug,
       volume = {42},
        pages = {229-236},
       adsurl = {https://ui.adsabs.harvard.edu/abs/1975A&A....42..229S}
}

@ARTICLE{sod1982,
       author = {{Soderhjelm}, S.},
        title = "{Studies of the stellar three-body problem}",
      journal = {\aap},
         year = 1982,
        month = mar,
       volume = {107},
       number = {1},
        pages = {54-60},
       adsurl = {https://ui.adsabs.harvard.edu/abs/1982A&A...107...54S}
}

@ARTICLE{sod1984,
       author = {{Soderhjelm}, S.},
        title = "{Third-order and tidal effects in the stellar three-body problem}",
      journal = {\aap},
         year = 1984,
        month = dec,
       volume = {141},
       number = {1},
        pages = {232-240},
       adsurl = {https://ui.adsabs.harvard.edu/abs/1984A&A...141..232S}
}

@ARTICLE{har1968,
       author = {{Harrington}, R.~S.},
        title = "{Dynamical evolution of triple stars.}",
      journal = {\aj},
         year = 1968,
        month = apr,
       volume = {73},
        pages = {190-194},
          doi = {10.1086/110614},
}

@ARTICLE{har1969,
       author = {{Harrington}, Robert S.},
        title = "{The Stellar Three-Body Problem}",
      journal = {Celestial Mechanics},
         year = 1969,
        month = jun,
       volume = {1},
       number = {2},
        pages = {200-209},
          doi = {10.1007/BF01228839},
}

@ARTICLE{brown1936c,
       author = {{Brown}, Ernest W.},
        title = "{The stellar problem of three bodies. III. The motions of the apse and node with applications to the Moon}",
      journal = {\mnras},
         year = 1936,
        month = nov,
       volume = {97},
        pages = {116},
          doi = {10.1093/mnras/97.2.116},
}

@ARTICLE{brown1936b,
       author = {{Brown}, Ernest W.},
        title = "{The stellar problem of three bodies. II. The equations of motion with a simplified solution}",
      journal = {\mnras},
         year = 1936,
        month = nov,
       volume = {97},
        pages = {62},
          doi = {10.1093/mnras/97.1.62},
}

@ARTICLE{brown1936a,
       author = {{Brown}, Ernest W.},
        title = "{The stellar problem of three bodies. I. Application of satellite theory}",
      journal = {\mnras},
         year = 1936,
        month = nov,
       volume = {97},
        pages = {56},
          doi = {10.1093/mnras/97.1.56},
}

@ARTICLE{ford2000,
       author = {{Ford}, Eric B. and {Kozinsky}, Boris and {Rasio}, Frederic A.},
        title = "{Secular Evolution of Hierarchical Triple Star Systems}",
      journal = {\apj},
         year = 2000,
        month = may,
       volume = {535},
       number = {1},
        pages = {385-401},
          doi = {10.1086/308815},
}

@ARTICLE{will2017,
       author = {{Will}, Clifford M.},
        title = "{Orbital flips in hierarchical triple systems: Relativistic effects and third-body effects to hexadecapole order}",
      journal = {\prd},
         year = 2017,
        month = jul,
       volume = {96},
       number = {2},
          eid = {023017},
        pages = {023017},
          doi = {10.1103/PhysRevD.96.023017},
}

@ARTICLE{Eldridge2022,
       author = {{Eldridge}, Jan J. and {Stanway}, Elizabeth R.},
        title = "{New Insights into the Evolution of Massive Stars and Their Effects on Our Understanding of Early Galaxies}",
      journal = {\araa},
         year = 2022,
        month = aug,
       volume = {60},
        pages = {455-494},
          doi = {10.1146/annurev-astro-052920-100646}
}

@ARTICLE{Marchant2021,
       author = {{Marchant}, Pablo and {Pappas}, Kaliro{\"e} M.~W. and {Gallegos-Garcia}, Monica and {Berry}, Christopher P.~L. and {Taam}, Ronald E. and {Kalogera}, Vicky and {Podsiadlowski}, Philipp},
        title = "{The role of mass transfer and common envelope evolution in the formation of merging binary black holes}",
      journal = {\aap},
         year = 2021,
        month = jun,
       volume = {650},
          eid = {A107},
        pages = {A107},
          doi = {10.1051/0004-6361/202039992}
}

@ARTICLE{Rein2012,
       author = {{Rein}, H. and {Liu}, S.-F.},
        title = "{REBOUND: an open-source multi-purpose N-body code for collisional dynamics}",
      journal = {\aap},
         year = 2012,
        month = jan,
       volume = {537},
          eid = {A128},
        pages = {A128},
          doi = {10.1051/0004-6361/201118085}
}

@ARTICLE{Horvat2018,
       author = {{Horvat}, Martin and {Conroy}, Kyle E. and {Pablo}, Herbert and {Hambleton}, Kelly M. and {Kochoska}, Angela and {Giammarco}, Joseph and {Pr{\v{s}}a}, Andrej},
        title = "{Physics of Eclipsing Binaries. III. Spin-Orbit Misalignment}",
      journal = {\apjs},
         year = 2018,
        month = aug,
       volume = {237},
       number = {2},
          eid = {26},
        pages = {26},
          doi = {10.3847/1538-4365/aacd0f}
}

@ARTICLE{Jones2020,
       author = {{Jones}, David and {Conroy}, Kyle E. and {Horvat}, Martin and {Giammarco}, Joseph and {Kochoska}, Angela and {Pablo}, Herbert and {Brown}, Alex J. and {Sowicka}, Paulina and {Pr{\v{s}}a}, Andrej},
        title = "{Physics of Eclipsing Binaries. IV. The Impact of Interstellar Extinction on the Light Curves of Eclipsing Binaries}",
      journal = {\apjs},
         year = 2020,
        month = apr,
       volume = {247},
       number = {2},
          eid = {63},
        pages = {63},
          doi = {10.3847/1538-4365/ab7927}
}

@ARTICLE{Meij2021,
       author = {{van der Meij}, Vincent and {Guo}, Difeng and {Kaper}, Lex and {Renzo}, Mathieu},
        title = "{Confirming NGC 6231 as the parent cluster of the runaway high-mass X-ray binary HD 153919/4U 1700-37 with Gaia DR2}",
      journal = {\aap},
         year = 2021,
        month = nov,
       volume = {655},
          eid = {A31},
        pages = {A31},
          doi = {10.1051/0004-6361/202040114}
}

@ARTICLE{Martins2005,
       author = {{Martins}, F. and {Schaerer}, D. and {Hillier}, D.~J.},
        title = "{A new calibration of stellar parameters of Galactic O stars}",
      journal = {\aap},
         year = 2005,
        month = jun,
       volume = {436},
       number = {3},
        pages = {1049-1065},
          doi = {10.1051/0004-6361:20042386}
}

\begin{appendix}

\section{MCMC analysis}\label{appa}
\begin{figure*}
\centering
 \includegraphics[width=1\textwidth]{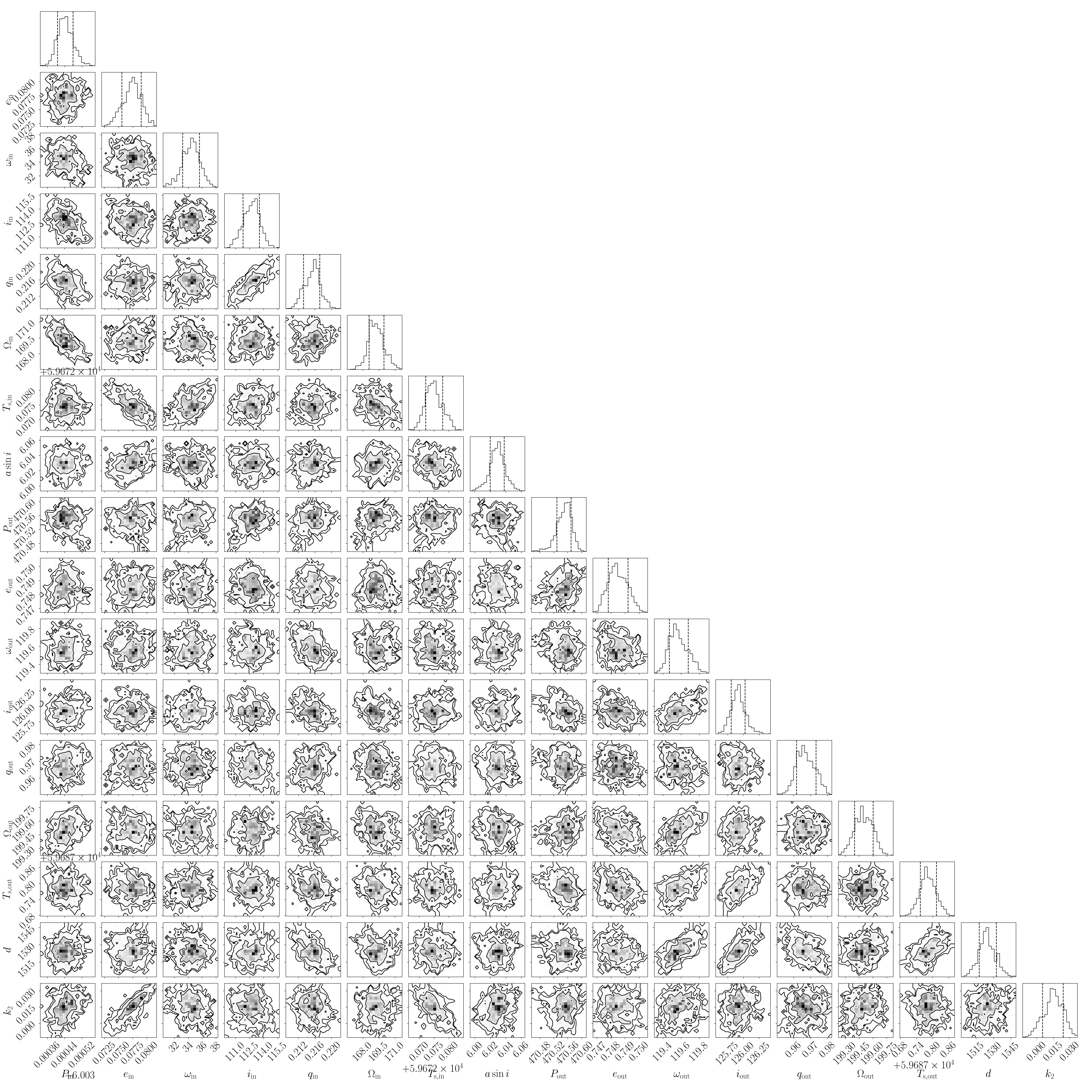}
 \caption{MCMC analysis for the model of HD~152246 with tidal interactions in Sect.~\ref{s:phoebe} with the total $\chi^2=1187$ constrained by RV and interferometry datasets. The corner plot shows uncertainties and correlations of 17 parameters, which were sampled with 34 walkers for 1300 iterations.}
\label{fig:corner}
\end{figure*}

In Table~\ref{tab:Phoebe-sol} we provided the best-fit values and the uncertainty of the adjusted parameters of the HD~152246 system for the N-body dynamical model with tidal interaction. Here, we provide more details of the solution, that is, we aim to characterise correlations between the parameters. This is because in the model with fixed inner and outer orbits many of these values would have been fully correlated. Here we demonstrate the important role of the orbital evolution providing additional parameter constraints allowing us to eventually break these correlations. In Figure~\ref{fig:corner} the corner-plot shows admissible solutions selected by the Markov chain Monte Carlo (MCMC) stochastic sampling, projected onto two-dimensional combinations of all parameters. Only a few pairs of parameters show weak correlation.

We point out some cases that make sense and could be readily understood. Among the parameters of the inner orbit, we note correlations among the pairs $(P_{\rm in},i_{\rm in})$, $(P_{\rm in},\Omega_{\rm in})$, $(P_{\rm in},q_{\rm in})$ or $(q_{\rm in},i_{\rm in})$.
Until now the inner orbit is not strongly resolved by the interferometric data, except for a tiny effect of wiggles seen on Fig.~\ref{fig:argperi}. RVs of star A represent the most accurate information about the inner orbit but they do not directly depend on some of its elements, such as the longitude of node $\Omega_{\rm in}$. Dependence on other parameters involves strong correlation, such as $q_{\rm in}$ and $i_{\rm in}$. As a result, these parameters need to be
constrained exclusively by orbital evolution, mainly through the
change in the semi-amplitude of star A RVs and its changing profile. Those are dependent primarily on $i_{\rm in}$, $e_{\rm in}$ and $\omega_{\rm in}$. The time evolution of these parameters depends on $P_{\rm in}$ and also on the octupole coupling on $q_{\rm in}$ (thereby providing a possibility to determine this parameter too). Still, this network of mutual constraints leaves behind their weak correlations.

The most correlated pairs of parameters among those of the outer orbit are $(i_{\rm out},\Omega_{\rm out})$, $(i_{\rm out}, \omega_{\rm out})$, $(\Omega_{\rm out},\omega_{\rm out})$, and so on. Here, $\Omega_{\rm out}$ is mainly restricted by orientation of the long axis of the outer orbit projected from the astrometric observations (Fig.~\ref{fig:argperi}), but this is truly determined by the longitude of the pericenter $\varpi_{\rm out}=\Omega_{\rm out}+\omega_{\rm out}$. Therefore, the expected correlation of the $(\Omega_{\rm out},\omega_{\rm out})$ pair. Similarly, $i_{\rm out}$ directly influences semi-amplitude of the outer star C RVs semi-amplitude, and in the same time sky-plane projection of the astrometric orbit, also dependent on $\omega_{\rm out}$. These constraints are again at the origin of their correlations.

Finally, distance to the system $d$ weakly correlated with several
parameters of the outer orbit, such as $T_{\rm s,out}$, $i_{\rm out}$ or $\omega_{\rm out}$, because all these parameters influence the size and the exact shape of the outer orbit projected onto the sky plane.

\section{Disentangling all three components of the spectrum}\label{appb}
We tried to include also the less massive component B of the inner binary in our disentangling effort using KOREL. We used the best CHIRON and HERCULES data from a limited interval of time over which the orbital elements did not change much. We fixed the orbital parameters provided by the N-body solution and listed in Table~\ref{tab:Phoebe-sol}. We also used the outer mass ratio $q_{\rm out}$,  but let $q_{\rm in}$ free to be adjusted to disentangle spectra of both components in the binary. KOREL converged to a reasonable value $q_{\rm in} \simeq 0.23$, but the statistical significance of the spectral lines of the B star remained at the level of noise (or only marginally exceeding the noise at best). Although not convincing at the moment, this test shows that lower-noise spectra taken by a larger aperture instrument may allow us to detect the B-star spectra in the future. An independent possibility to constrain the physical parameters of the B star will be provided by future photometry of mutual eclipses.

\end{appendix}

\end{document}